%% file: main.tex
\documentclass[acmsmall,screen,nonacm]{acmart}

\input{preamble.tex}

\begin{document}

\title{Proof-producing Derivation of a Modern Regular Expression Matcher in Rocq}

\author{Kacper F. Korban}
\correspondingauthor
\orcid{0009-0000-3878-2552}
\affiliation{%
  \institution{EPFL}
  \city{Lausanne}
  \country{Switzerland}
}
\email{kacper.korban@epfl.ch}

\author{Aurèle Barrière}
\orcid{https://orcid.org/0000-0002-7297-2170}
\email{aurele.barriere@cnrs.fr}
\affiliation{%
  \institution{CNRS, ENS de Lyon, Inria, Université Claude Bernard Lyon 1, LIP}
  \city{Lyon}
  \country{France}
}

\author{Clément Pit-Claudel}
\orcid{0000-0002-1900-3901}
\affiliation{%
  \institution{EPFL}
  \city{Lausanne}
  \country{Switzerland}
}
\email{clement.pit-claudel@epfl.ch}

% Page limit 20 (including AI Use) (excluding Data-Availability Statement)

\begin{abstract}
  We present a formally verified, low-level regular expression matcher implementing the linear PikeVM algorithm.
  Instead of writing and verifying the low-level implementation directly, we present a methodology to derive C code from a preexisting formally verified high-level model of the algorithm, using a mix of relational compilation and traditional verified compilation.
  Combining our compilation correctness proofs with the high-level model proof, we obtain the first specification-to-specification verification of a regex matcher, relating the Warblre JavaScript regex semantics to the CompCert Clight semantics.
  Our compilation pipeline defines an intermediate representation, and allows the final code to switch between different implementations of some templated components specified by contracts.
  We present a technique to transfer invariants proved on the high-level model of the algorithm through the compilation chain, enabling the verified use of bounded and efficient data-structures.
  We demonstrate that our derived verified code can integrate into the V8 JavaScript engine.
  Our resulting implementation is fast; it clearly outperforms the only other verified PikeVM implementation, and performs faster than the existing unverified PikeVM implementation of V8 and similarly to the unverified PikeVM implementation in the state-of-the-art Rust Regex crate.
\end{abstract}

\maketitle

\section{Introduction}\label{sec:intro}
\input{chapters/intro.tex}

\section{Overview}\label{sec:overview}
\input{chapters/overview.tex}

\section{Relational Compilation to \ir}\label{sec:relational-compilation}
\input{chapters/relational_compilation.tex}

\section{Compilation to Clight}\label{sec:compilation-to-clight}
\input{chapters/compilation_to_clight.tex}

\section{Evaluation}\label{sec:eval}
\input{chapters/case_studies.tex}

\section{Discussion and Future Work}\label{sec:discussion}
\input{chapters/discussion.tex}

\section{Related Work}\label{sec:related-work}
\input{chapters/related_work.tex}

% \section{Conclusions}\label{sec:conclusions}
% \input{chapters/conclusions.tex}

\section{AI Use}\label{sec:ai-use}
We used AI tools for coding, running self-contained implementation experiments, reviewing code (including specifications) and brainstorming implementation solutions and approaches. Specifications (including main theorem statements and language semantics) were written and reviewed by the researchers involved in the project. AI use was concentrated on the proofs of the compiler to Clight and, to a smaller extent, its implementation. We used coding agents (Claude Code, Codex, OpenCode) with OpenAI and Anthropic models.

% If AI tools were used to create code, proofs, data, tests, or other research artifacts, include a clearly identifiable “AI Use” section/myparagraph in the main text of the paper describing which AI tools were used and how they were employed.
% When using Artificial Intelligence to conduct research, including the design and methodology of the research project, creation and selection of data sources, designing experiments, generation and collection of data, coding, implementing models, running simulations, data analysis, testing, validating results, deploying software, archiving data and code for reproducibility, or any other aspects of the research lifecycle that are directly relevant to the conclusions of the research underlying the Work, the specific use(s) of AI tools must be described in detail in the methods section of the Work. This includes the creation of artifacts that are directly relevant to the conclusions of the research, such as code, datasets, and charts or figures that rely on the AI tools.

\section*{Data-Availability Statement}
The artifact accompanying this paper contains our infrastructure to derive a verified low-level implementation of a regex matcher that is printed to C. The artifact is a Rocq project that contains:
\begin{itemize}
  \item The definitions, proof automation and setup to relationally compile the Linden matcher algorithm.
  \item The verified compiler from our IR (\ir{}) to Clight, including verified implementations for all necessary templated components.
  \item Build automation and configuration to print the matcher to C.
\end{itemize}
The Rocq development is provided as anonymized supplementary material. The supplementary material does not include the V8 integration or benchmark code and data.
The artifact will be submitted for artifact evaluation.

\begin{acks}
  We thank Jérémy Thibault for sharing tips and knowledge about CompCert.
  This research was funded in part by the Swiss National Science Foundation (SNSF) grant number 10003649.
\end{acks}

% State whether an artifact exists, its limitations, and whether it will be submitted for artifact evaluation. Use anonymized links during review.
% To help readers understand the state of the intended artifact, we ask you to add a section right before references titled Data-Availability Statement in the initial submission. This will not count toward the page limit, but please limit it to at most a few paragraphs (usually one myparagraph suffices).

% In it, indicate whether an artifact exists, its nature and limitations, and whether it will be submitted for Artifact Evaluation. This section should ideally also include links to preliminary versions of (anonymized) artifacts, datasets, and so on that reviewers may find useful (but are not obliged to follow). The statement is not meant to be a detailed description of how to use the artifact; that should accompany the artifact itself.

% It is understood that some papers have no artifacts but, given the broad range of what constitutes an artifact, it would be helpful to readers to explain why the paper has none.

% Accepted papers that fail to provide an artifact after promising one will be asked to explain why they did not do so. Artifact Evaluation submission will closely follow paper notification, so make sure you check the Artifact Call as soon as you submit your paper.

\input{bibliography.tex}

\appendix
\input{chapters/appendix.tex}

\end{document}

%% file: preamble.tex
\input{code-highlights.sty}
\usepackage[frozencache=true,cachedir=.]{minted}
\makeatletter
\patchcmd{\minted@defstyle@load}{.style.minted}{.tex}{}{\PackageError{arxiv}{Cannot patch minted style filename}{}}
\patchcmd{\minted@highlight@i}{.highlight.minted}{.tex}{}{\PackageError{arxiv}{Cannot patch minted highlight filename}{}}
\makeatother
\usepackage{multicol}
\usepackage{listings}
\usepackage{enumitem}
\usepackage{xcolor}
\usepackage{xspace}
\usepackage[font=small,skip=2pt]{caption}
\usepackage{wrapfig}

\definecolor{rouge}{HTML}{E30613}
\definecolor{groseille}{HTML}{B51F1F}
\definecolor{leman}{HTML}{00A79F}
\definecolor{canard}{HTML}{007480}
\definecolor{ardoise}{HTML}{413D3A}
\definecolor{perle}{HTML}{CAC7C7}

\newcommand{\rocq}[1]{\mintinline[escapeinside=@@]{coq}|#1|}
\newcommand{\mrocq}[1]{\text{\rocq{#1}}}
\newcommand{\C}[1]{\mintinline{C}|#1|}
\newcommand{\mC}[1]{\text{\C{#1}}}

\newcommand{\ir}{PIR}

\setminted{ignorelexererrors=true}
\setminted{fontsize=\small}

\newcommand{\myparagraph}[1]{\emph{#1}}

\newcommand{\IR}{\mathsf{PIR}}
\NewExpandableDocumentCommand{\var}{o m}{\ensuremath{\mathit{#2}\IfValueT{#1}{_{#1}}}}
\newcommand{\sym}[1]{\ensuremath{\mathsf{#1}}}
\newcommand{\semname}[1]{\ensuremath{\mathsf{#1}}}
\newcommand{\irassert}[1]{\{\,#1\,\}}
\newcommand{\irrun}[3]{#1\,;\,#2\rightsquigarrow#3}
\newcommand{\irconst}[1]{\mathsf{#1}}
\newcommand{\ircode}[1]{\ensuremath{\mathtt{#1}}}
\newcommand{\irstep}{\longrightarrow_{\IR}}
\newcommand{\irsteps}{\longrightarrow_{\IR}^{*}}
\newcommand{\irinstep}[2]{\xrightarrow{#1}_{\mathsf{#2}}}
\newcommand{\irlookup}[3][]{#2.\semname{regs}_{\mathsf{#1}}[#3]}
\newcommand{\irupdate}[4][]{#2[#3 \mapsto #4]_{\mathsf{#1}}}
\newcommand{\irdelete}[3][]{(#2 \setminus #3)_{\mathsf{#1}}}
\newcommand{\irlength}{\operatorname{length}}
\newcommand{\ircapacity}{\semname{stack\_capacity}}
\newcommand{\staterel}[1]{#1\,\sim\,}

\newcommand{\seenrepr}{\mathrel{\approx_{\mathsf{as\_list}}}}
\newcommand{\inprepr}{\mathrel{\approx_{\mathsf{input}}}}
\newcommand{\Clight}{\mathsf{Clight}}

\newcommand{\clightsteps}{\longrightarrow_{\Clight}^{*}}
\newcommand{\newadd}[1]{{\color{teal}#1}}

\newcommand{\length}[1]{|#1|}
\newcommand{\regexset}{\mathsf{RE}_{\Sigma}}

\newcommand{\rust}{Rust-lang/Regex\xspace}

%% file: chapters/intro.tex
Regular expressions (or \textit{regexes} for short) are ubiquitous in modern software.
They appear anywhere from lexers to syntax highlighters, from agent permission rules to malware scanning.
They have been reported to appear in more than 30\% of JavaScript and Python modules in \texttt{npm} and \texttt{PyPi}~\cite{redos_impact}.
Over time, regex engines have developed an impressive array of efficient matching techniques including mixing specialized strategies for different feature subsets~\cite{rust_regex_internals}, JIT compilation to native code~\cite{v8_tier_up}, or even SIMD acceleration~\cite{hyperscan}.

Alongside these matching techniques, regex languages and semantics have also profoundly evolved.
Today, the regexes found in programming languages and popular libraries extend traditional regular expressions with new features: lookarounds, lazy quantifiers, anchors, character classes\dots~
Some of these features, like backreferences, fundamentally change the complexity of the matching problem~\cite{algopatternsstrings_aho}, while some redefine the matching problem itself.
When matching a regex with \textit{capture groups}, an engine should return
a substring that was matched by the whole regex, as well as the range of the input string that was last matched by each subexpression inside parentheses.
For instance, when matching the regex \texttt{(a|b)*} on the string "abc", engines return that the whole regex matched the substring "ab", and that in the last iteration the inner capture group matched the substring "b".
With these, regexes no longer represent languages, but rather programs that extract substrings.

While the introduction of such useful features has certainly played a role in their wide adoption, they have also presented engines with many new challenges.
First, regex semantics have become surprisingly complex: the ECMAScript specification of the JavaScript language dedicates 40 pages to the syntax and semantics of regexes~\cite{ecma_2026}.
Second, the semantics also differ significantly between languages~\cite{lingua_franca,reexamine_backref} as they use different rules to select the substrings to return, which prevents the adoption of a unique, universal engine.
For instance, POSIX, Python and JavaScript regexes all disagree on the substrings that should be returned when matching \texttt{(|a)*b|abc} on "abc".

Between these subtle semantics and the advanced matching techniques, developing correct regex engines can be prohibitively complex.
Regex engines often suffer from memory safety issues, mismatches between algorithm and specification, and implementation bugs.
Many engines also rely on backtracking algorithms with an exponential time complexity (even in cases where it could be avoided), making them vulnerable to \textit{ReDoS} (regex denial-of-service) attacks~\cite{freezing_the_web}. Such complexity issues frequently endanger software: at the time of writing, more than 200 CVEs have already been published in the category "Inefficient Regular Expression Complexity" (CWE-1333) in 2026 alone.

As a result, there is a vast and active research conducted around modern regexes, their semantics, their algorithms, and their formal verification.
Recent results include new linear-time algorithms~\cite{regelk,memo_atomic_groups,resharp,dotnet_pldi,synchronizing_counting,efficient_lookarounds}, complexity class characterizations~\cite{uezato_rewblk,js_compclass,complexity_backref}, expressive power characterization~\cite{lookahead_backref}, and many verified high-level regex algorithms in interactive proof assistants~\cite{Linden,coqlex,verbatim,verbatim_pp,lean_regex,verified_lookarounds,lean_lookarounds}.
Despite these efforts, to this day, \textbf{there is still no verified, low-level implementation of a matcher for realistic regex semantics}.

This is not a regex-specific issue.
In general, there is a substantial gap between the verification of the high-level model of an algorithm in an interactive proof assistant, and the verification of a low-level implementation of that algorithm.
Low-level efficient implementations are not easily derived from high-level algorithm models as one faces many lowering challenges, such as going from a functional model to an imperative program, going from a shallowly embedded model to a deeply embedded language, or switching to efficient data structures and memory representations.

In this work, we focus on modern regex engines, and bridge the gap between these verified high-level algorithms and their verified implementation.
We present the first formally verified low-level implementation of an algorithm, the PikeVM, that constitutes the core of several modern linear-time regex engines such as RE2, Go or the Rust Regex crate~\cite{re2,go_regexp,rust_regex}.
The algorithm supports a subset of JavaScript regexes that includes capture groups, and is faithful to the unique JavaScript regex semantics.
Our low-level implementation is derived from a high-level model of the algorithm~\cite{Linden}.
Composed with an existing proof relating that model to a mechanization of the ECMAScript regex chapter~\cite{Warblre}, our work constitutes the \textbf{first specification-to-specification verification of a regex matcher}, from ECMAScript to C.
We present a methodology to derive the low-level code from the model, combining relational compilation and traditional verified compilation.

Our matcher is not only verified.
It is designed to be integrated into a full engine: we demonstrate that it can directly replace the existing unverified PikeVM implementation in V8, the JavaScript engine used by Google Chrome and Node.js.
It is also extensible, and can be straightforwardly adapted to fit new optimizations and changes in the high-level algorithm.
It is fast: it clearly outperforms the Lean-Regex verified PikeVM implementation, performs faster than the existing unverified PikeVM implementation of V8, and performs similarly to the unverified PikeVM in the \rust engine.

We report on the following contributions:
\begin{enumerate}
  \item The first low-level linear-time matcher proved against realistic regex semantics.
  \item An infrastructure that links our engine to the V8 runtime.
  \item A verified compilation framework specialized to the domain of regex matching algorithms.
  \item A new technique to transfer algorithm-specific properties about the source program to the verified low-level code, justifying the use of optimized data representations and operations.
  \item A new technique that extends relational compilation, from tail-recursive functions to loops.
  \item A verified compiler targeting CompCert's Clight~\cite{Clight09}, that enables flexible data representation choices using \textit{templated components}. These components can then be implemented using verified Clight functions or assumed external implementations.
\end{enumerate}

\myparagraph{Outline} We present background on the PikeVM and an overview of our approach in~\autoref{sec:overview}, then relational compilation from a high-level model to a new IR in~\autoref{sec:relational-compilation}, and verified compilation to Clight in~\autoref{sec:compilation-to-clight}.
Finally, we evaluate the integration, extensibility, scaling and performance of our derived matcher in~\autoref{sec:eval}. The remaining sections conclude and present related work.

%% \myparagraph{Artifact} The artifact is a verified linear regex matching engine implementation in a low-level language, along with the associated verified compilation framework and supporting infrastructure.

\myparagraph{Supplementary Material} Our Rocq definitions and proofs, and a copy of our generated code, are provided as supplementary material.

%% file: chapters/overview.tex
%We present the PikeVM algorithm, then a high-level overview of our compilation procedure.

\subsection{Background: Backtracking semantics and Verified PikeVM algorithm}
% implementation details about Linden's PikeVM

The PikeVM algorithm is a regex matching algorithm used in several linear-time regex engines, such as \rust, RE2 or Go~\cite{rust_regex,go_regexp,re2}.
It is an extension of the traditional Thompson NFA simulation technique~\cite{thompson68}, but extended to support \textit{backtracking semantics} (defined below), and modern features such as capture groups.
Just like Thompson NFA simulation, it takes as inputs a description of the NFA of a regex and an input string, and explores several paths of this NFA in parallel.
This explanation focuses on the operations and elements manipulated by the PikeVM, not the inner workings of the algorithm itself. For a thorough description, we refer the reader to~\cite{regexp_vm_approach}.

\subsubsection{Backtracking Semantics}

Modern regex engines extract substrings from the input string that correspond to matches of the regex and its capture groups.
There are, however, many ways that some regexes could match: there are three possible matches of \texttt{(a)|(ab)} in "caba".
Regex languages then use different disambiguation policies.
Some languages, like POSIX regexes, return the \textit{leftmost-longest} match of the regex occurring in the string.
But most (including Perl, Java, JavaScript, Python, .NET, Go, Rust) prefer \textit{backtracking semantics} (or \textit{leftmost-greedy}): the engine should prioritize the first match that a backtracking algorithm would find.
Disjunctions favor the left branch; quantifiers prioritize more iterations (unless they are defined as \textit{lazy}, in which case they prioritize fewer iterations).
In the example above, they return a match of the regex on the first "a", the first capture group is set to "a", and the second stays undefined.
The PikeVM ensures that this priority is respected, and always returns the top-priority result of backtracking semantics.

\subsubsection{Supported Regexes}
% big pipe to separate syntax definition from disjunction
\newcommand{\bpipe}{\;\bigm|\;}

We focus on the subset of JavaScript regexes supported by the PikeVM.

$$\text{Supported subset}~ \regexset: \quad r := \varepsilon \bpipe c \bpipe r|r \bpipe rr \bpipe (r) \bpipe \var{anc} \bpipe r\{\var{min},\var{max}\} \bpipe r\{\var{min},\var{max}\}?$$

In such regexes, $c$ denotes a character descriptor, which can be a single character in an alphabet $\Sigma$, a character class (\texttt{[i-p]} denotes any letter between \texttt{i} and \texttt{p}), a character class escape (\texttt{\textbackslash d} denotes digits), a dot to denote any character\dots
Then, $\var{anc}$ denotes \textit{anchors}: assertions that can be checked by looking at the immediate surroundings. For instance, $\hat{}$ and $\$$ denote the beginning or end of the string.
Finally, $r\{\var{min},\var{max}\}$ is a quantifier, with at least \var{min} iterations and at most \var{max} (which can be infinite). $r\{\var{min},\var{max}\}?$ denotes a lazy quantifier. We can define $r\ast, r\ast?, r+, r+?, r?$ and $r??$ as syntactic sugar for quantifiers in that shape: for instance $r\ast?$ is represented as $r\{0,\infty\}?$.

Other modern features (lookarounds, backreferences, atomic groups) are typically not supported by the PikeVM, although PikeVM extensions for JavaScript lookarounds have been presented~\cite{regelk}.

\subsubsection{Bytecode NFA Compiler}
Before running the PikeVM, one must first convert the regex into a bytecode representing its extended NFA.
In this representation, the NFA is a list of bytecode instructions, each of which represents a state of the NFA. Edges between states correspond to successor relations between instructions.
A compiler from regex to bytecode can be obtained recursively from the regex, following the Thompson NFA construction~\cite{thompson68}, with a few extensions.

First, to handle the priority of backtracking semantics, the bytecode includes a \rocq{Fork @\var[1]{\ell}@ @\var[2]{\ell}@} instruction (generated at each disjunction or quantifier), that has two successor states (at labels \var[1]{\ell} and \var[2]{\ell}). These two labels are ordered, and indicate that a path that goes through \var[1]{\ell} has higher priority than one going through \var[2]{\ell}.
Second, some bytecode instructions contain capture group operations, to indicate how capture groups are opened and closed along a path.
For instance, the \rocq{Open 4} instruction signifies the opening of capture group 4, and has an implicit edge to the next instruction in the bytecode.
For JavaScript regexes specifically, the value of capture groups can also be reset (in the JavaScript semantics, entering a quantifier resets the value of capture groups defined within that quantifier).
Finally, to correctly model the unique behavior of JavaScript nullable quantifiers~\cite{regelk}, the compiler must also generate instructions (\rocq{Begin} and \rocq{End}) around quantifier iterations, checking for progress (iterations matching the empty string are not allowed in JavaScript).
For instance, we provide below the bytecode corresponding to the extended NFA of the regex \texttt{(a)*}, where the parentheses define capture group 1. Each instruction is preceded by its label: its position within the list.

\begin{wrapfigure}{r}{0.5\textwidth}
\begin{minted}{C}
0: Fork 1 7  // iterate or skip the star
1: Begin     // enter the star
2: Reset 1   // reset group 1
3: Open 1    // open group 1
4: Consume a // try to read a
5: Close 1   // close group 1
6: End 0     // check progress, then go to 0
7: Accept    // accepting state
\end{minted}
\end{wrapfigure}

The NFA bytecode compiler itself is rather straightforward and not specific to the PikeVM algorithm: for instance, the \rust engine uses the same NFA to execute both the PikeVM and a memoized backtracker.

\subsubsection{The PikeVM interpreter}
Once the regex has been compiled, the PikeVM itself interprets this bytecode to find the top-priority path in the NFA corresponding to the input string.
This interpreter can be seen as a function of type \rocq{bytecode -> string -> option (group_map)}, where \rocq{group_map} is a data structure that maps each group index to either \textit{Undefined} or a range of the input string indicated by its start and end indices.
The result is an option: a \rocq{None} result indicates that there is no match for this regex on this string.

This exploration is done by handling multiple \textit{threads}, representing paths in the automaton that could lead to a match.
All threads are synchronized on the same input position, and the algorithm starts at the beginning of the string and progresses towards its end.
Threads themselves consist of three elements: a program counter $\var{pc}$, a group map $\var{gm}$, and a boolean \var{b}, which indicates if in the current path, a character has been read since last encountering a \rocq{Begin} instruction.

The PikeVM algorithm maintains and updates the following components during execution:

\begin{minted}{coq}
Record pike_vm_state: Type := PVS { inp: input; active: list thread;
  best: option thread; blocked: list thread; seen: set (nat*bool) }.
\end{minted}

\begin{itemize}
\item an input string, which can be read from and advanced.
\item a list of active threads that have yet to be explored, ordered by priority.
\item an optional thread corresponding to the top-priority match that has been found so far.
\item a list of blocked threads, containing higher-priority threads that have successfully advanced to the next input position, but that are stored there until every active thread has caught up.
\item a \textit{seen} set, containing pairs of program counters and booleans. In order to execute in linear time, the PikeVM algorithm ensures that it never explores the same paths twice. It then stores into this set every pair of program counter and boolean it has explored for the current input position. Whenever all threads have advanced and the algorithm moves on to the next character, this set is reset to be empty.
\end{itemize}

The PikeVM behavior can then be defined by a series of steps modifying its state until a final state is reached. The PikeVM considers the head of the \rocq{active} list and executes its instruction.
Once the active list is empty, the input advances, and the \rocq{blocked} list becomes \rocq{active}.
Executing a \rocq{Fork} instruction creates a new copy of the current thread on top of the \rocq{active} list.
Executing a \rocq{Consume} instruction moves the current thread from \rocq{active} to \rocq{blocked}.
Executing an \rocq{Open} instruction changes the group map of the current thread, and increments its program counter.

%% \myparagraph{Example steps of the PikeVM}
%% The PikeVM behavior can then defined by a series of steps modifying its state until a final state is reached. The PikeVM considers the head of the \rocq{active} list and executes its instruction.
%% Once the active list empty, the input advances, and the \rocq{blocked} list becomes \rocq{active}.

%% For instance, consider the previous NFA bytecode of \rocq{(a)*}.
%% Consider a thread $t_4$, whose $\var{pc}$ is 4 and \rocq{b} is false, and a thread $t_0$, whose $\var{pc}$ is 0 and \rocq{b} is false.
%% In a PikeVM execution, the state
%% \texttt{\{input = "aa", active = [t4,t0]; blocked = []; best = None; seen = empty\}}
%% then becomes the state \texttt{\{input = "aa", active = [t0]; blocked = [t5]; best = None; seen = \{(4,false)\}\}},
%% where $t_5$ is a copy of $t_4$ with its $\var{pc}$ set to 5 and \rocq{b} set to \rocq{true}.
%% Since $t_4$ was at a \rocq{Consume} instruction and the head of the input does contain an \rocq{a}, the thread advances to the next instruction and is moved to the \rocq{blocked} list.
%% After one more step, the state becomes
%% \texttt{\{input = "aa", active = [t1,t7]; blocked = [t5]; best = None; seen = \{(4,false),(0,false)\}\}},
%% where $t_1$ and $t_7$ are copies of $t_0$ with their $\var{pc}$ set to 1 and 7 respectively.
%% Since $t_0$ was at a \rocq{Fork} instruction, it generated two new active threads, with the top-priority one $t_1$ occupying the head of the list.

\subsubsection{The PikeVM in Linden}
\label{sec:linden_pikevm}
The PikeVM model that we compile is the one defined in Linden~\cite{Linden}.
Linden contains a compiler from a regex into bytecode.
Then, the PikeVM is defined using two functions, a step function (given a PikeVM state and computing the next one), and a loop function (that iterates this step until a final state is reached).
This model has been proved to terminate, to execute in a linear number of steps, and to always return the top-priority result as described by the Warblre~\cite{Warblre} mechanization of the 2023 edition of the ECMAScript standard regex chapter.

Recently, the model has also been extended with optimizations that avoid the creation of some threads: \textit{prefix acceleration} (using a substring search routine) and \textit{predicated forks} (adding tests inside \rocq{Fork}).
We discuss how we support these optimizations in \autoref{sec:prefix} and \autoref{sec:branch}.

%% \subsubsection{Intuition on the PikeVM algorithm}

%% PikeVM, like any other regex matching engine, can be thought of as a function with a signature \rocq{regex -> string -> option (index * capture_groups)}. Then, it could be split into two parts: compiler and interpreter. The compiler takes a regex and converts it into a fairly standardized bytecode, where the interpreter is responsible for the heavy lifting and actually doing the matching. The PikeVM works the following way: it simulates running multiple possible \rocq{thread}s synchronized at the same input index. It keeps a stack of \rocq{active} \rocq{thread}s---ones that haven't read the current character---and \rocq{blocked} \rocq{thread}s that already did.

%% <some code snippets or examples to explain?>

\subsection{Goal: Certified low-level PikeVM matcher}
\label{sec:goals}

Our main goal is to semi-automatically derive an efficient and verified low-level matcher from Linden’s verified PikeVM algorithm, while reusing its existing correctness proof, and without depending on extraction. The end-product is a verified regex matcher with the following shape:
\begin{minted}{C}
pikevm_result *pikevm_matcher(
  void *runtime_context, pikevm_instr *code, unsigned int code_length,
  void *input, unsigned int input_length
) { initialize_state; COMPILED_PIKEVM; clean_up_state; return result; }
\end{minted}

To achieve efficiency and practicality, we are also guided by the following \textbf{lowering goals}:
\begin{itemize}[wide, topsep=2pt]
\item \textbf{Templated Components:} It should be possible to use different implementations for some components.
  This allows us to integrate our derived code into different host engines, which may internally represent input strings differently.
  Also, different data-structure implementations offer space-time tradeoffs~\cite{regelk}, and our low-level code should not commit to one specific implementation.
  These parts of the code, that we can prove modularly, are called \textit{templated components}.
\item \textbf{Bounded Representations:} Unbounded data structures are comfortable for high-level model verification, but should be safely translated into concrete, efficient, fixed-size ones. Specifically, it should be possible to represent the lists in the PikeVM as arrays of known capacity.
\item \textbf{Program-specific Properties Transfer:} It should be possible to exploit program-specific properties proved on the high-level model, to justify low-level implementations. Concretely, a naive implementation of the PikeVM seen sets is an array of booleans, but its resetting cost is linear in the size of the bytecode. Specifically for the PikeVM, we would like to use instead an array of integer \textit{generation timestamps}, recording when each element was visited. Checking for membership then becomes a comparison to the current generation timestamp, and resetting simply increases the current generation, in constant time. The correctness of this implementation depends on this generation value not overflowing, which can be proved true specifically for the PikeVM.
\end{itemize}

%% The desired matcher correctness informally states that calling the low-level matcher with a regex $\var{r}$ and input $\var{s}$ terminates and returns a value $\var{v}$ that represents the result of the verified Linden PikeVM algorithm. This correctness theorem should prove spec-to-spec correspondence, relating an execution in realistic low-level language semantics to a realistic regex matching specification.

\subsection{Our compilation procedure}

\begin{figure}
  \includegraphics[width=\textwidth]{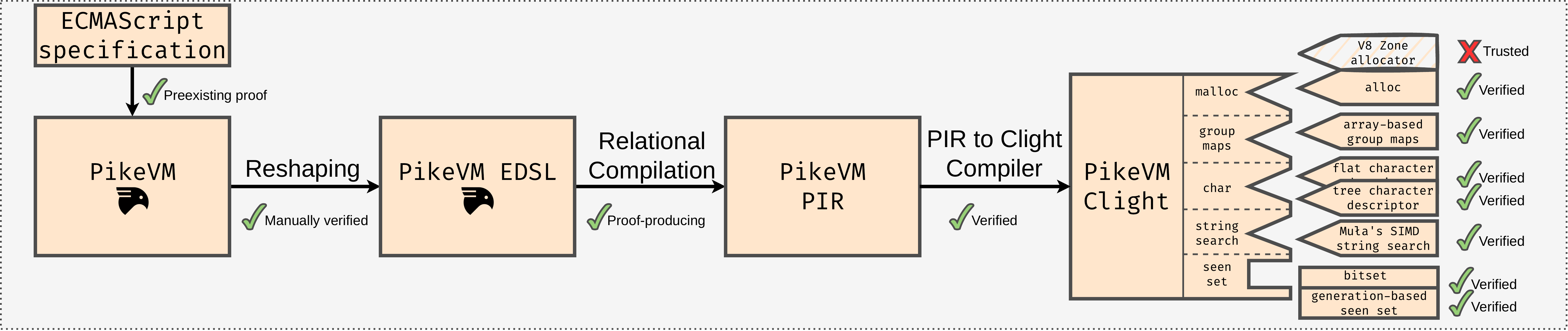}
  \caption{Certifying compilation pipeline from Linden's PikeVM to a Clight matcher. Relational compilation translates the shallowly embedded algorithm to our IR (\ir{}), then our verified compiler lowers the \ir{} program to Clight. Our Clight compiler uses templated components for runtime functions and seen sets.}
  \label{fig:compilation_procedure}
\end{figure}

The full compilation procedure can be described as follows (we also visualize it in \autoref{fig:compilation_procedure}).

\myparagraph{0. Manual reshaping} Before compilation, we manually syntactically reshape the source Linden PikeVM algorithm by flattening the control flow and exposing state updates using a DSL.

% Before compilation, we manually reshape Linden’s PikeVM into the syntactic form expected by our relational compiler. The relational compiler recognizes named state updates and control-flow constructs, so the source must expose them in the form expected by its compilation lemmas. We prove the reshaped definition equivalent to the original, so that the final correctness theorem still applies to the original Linden algorithm. This preparation removes intermediate data structures and expresses state construction as a sequence of small updates; concretely:
% \begin{enumerate}[wide, topsep=2pt]
%   \item We remove intermediate proof-oriented data structures by manual deforestation~\cite{deforestation}.
%   \item We rewrite the way new PikeVM states are constructed. Instead of calling a state constructor with a new list of arguments, we construct the new state value as a sequence of state value reassignments using our EDSL---a set of definitions that perform small updates on the PikeVM state. The code using our EDSL looks as follows: \rocq{let/d pvs := clear_active pvs in pvs}
% \end{enumerate}

\myparagraph{1. Relational compilation} The adjusted program is still a shallowly embedded Gallina definition; our compiler needs a deeply embedded syntax tree to traverse. We use relational compilation to reify it into our intermediate language (\ir{}), while relating the resulting program to the source. The IR is expressive enough for the PikeVM and simple enough to compile to Clight.

The key characteristics of \ir{} (described in more detail in \autoref{sec:ir}) are:
\begin{enumerate}
  \item fixed numbers of per-type registers, which can be mapped to Clight locals;
  \item operations on PikeVM datatypes, such as stacks, seen sets, and group maps;
  \item simple control flow (sequences, conditionals, switches, and loops).
\end{enumerate}
%% The semantics of the IR are written in small-step style using explicit continuations, in a similar style to that of \citeauthor{Blazy_2024}~\cite{Blazy_2024}. The continuations make control flow explicit in the compiler correctness proof. Representative semantics rules are shown in \autoref{sec:relational-compilation}.

%\todo{make a macro to refer to goals} didn't have time

Our relational compilation procedure can translate tail-recursive source definitions to \ir{} loops. To achieve \textbf{bounded representations} and \textbf{program-specific properties transfer}, we also introduce a semantics-instrumenting technique for carrying, through relational compilation, properties about Gallina programs to properties about \ir{}.

The result of this step is a \ir{} term and a certificate of the following shape:
\begin{align*}
& \exists\, \var{pikevm}_{\IR},\; \forall\, \var{code},\, \var{s} \in \Sigma^{*},\, \var{st}. \; \semname{init\_state}\, \var{code}\, \var{s} \sim\ \var{st}\, \implies \\
& \quad \exists\, \var[1]{st}.\, (\var{pikevm}_{\IR},\,\var{st})\, \irsteps\, \var[1]{st} \,\wedge\, \semname{pikevm}\, \var{code}\, (\semname{init\_state}\, \var{s}) \,\sim\, \var[1]{st}
\end{align*}
In prose, this means that we can derive a compiled \ir{} program $\var{pikevm}_{\IR}$ such that: if we start from a \ir{} state $\var{st}$ related to the initial logical PikeVM state, then $\var{pikevm}_{\IR}$ executes to a state $\var[1]{st}$ that is related to the result of the logical \semname{pikevm}.

\myparagraph{2. Verified compilation to Clight}
To get an executable program out of the relationally compiled \ir{} definitions, we write and verify a compiler from \ir{} to Clight. This compiler benefits from the instruction-like structure of \ir{}, especially from the fixed number of registers, which makes it easier to compile down---no scopes/environments to manage.

To support \textbf{templated components} that we can switch and prove modularly, we adopt a \textit{contract-based} strategy: for a restricted set of components, the compiler provides behavioral contracts.
Then, the compiled matcher can use any representation satisfying the contract without changing the compilation proof. Each templated component can be supplied by either:
\begin{enumerate}
  \item a trusted external implementation, whose satisfaction of the contract remains unverified.
  \item a verified Clight implementation, with a proof that its body satisfies its contract under its stated dependencies.
\end{enumerate}
These components' implementations are then compiled either to function calls (which we call \textit{runtime functions}), or inlined in the generated code (for \textit{seen-set} implementations).
We provide verified Clight implementations for all the runtime functions, and several seen-set implementations, and allow each component to be selected independently as a verified Clight implementation or an external implementation. The templated components are described in \autoref{sec:contract-based-runtime-interfaces}.

The certificate of the compiled Clight matcher should have (under some validity constraints) the following simplified shape:
\begin{align*}
& \forall\, \var{r} \in \regexset,\, \var{s} \in \Sigma^{*},\, \var{R}.\; \exists!\, \var{v}.\; \\
& \quad \{\langle\semname{PIR\_to\_Clight}\, \var{pikevm}_{\IR}\rangle(\langle\semname{compile}_{\sym{Linden}}\, \var{r}\rangle,\, \var{s}) \;|\; \semname{resources} \,\ast\, \var{R}\} \;\clightsteps\; \\
& \quad \{\mC{return}\, \var{v} \;|\; \var{v} \mapsto \langle\semname{pikevm}\, (\semname{compile}_{\sym{Linden}}\, \var{r})\, \var{s}\rangle \,\ast\, \semname{resources} \,\ast\, \var{R}\}
\end{align*}
This certificate states that a call to the compiled Clight matcher $\semname{PIR\_to\_Clight}\, \var{pikevm}_{\IR}$ with the bytecode for a regex $\var{r}$ and an input $\var{s}$ (with some \semname{resources} passed in memory) steps to a return state with some value $\var{v}$ and the returned memory contains the result of the logical \semname{pikevm} at the location $\var{v}$. This execution also returns the ownership of the \semname{resources} and an arbitrary frame $\var{R}$.

\myparagraph{Using the engine} The generated PikeVM is a set of Clight functions. The code can be printed to C using the existing printer from CompCert, compiled, and integrated within a host engine; these steps and the host integration involve additional assumptions or verification (\autoref{sec:integration}).

%% file: chapters/relational_compilation.tex
Our goal is to obtain imperative code for Linden's functional PikeVM while retaining its correctness guarantees. The first step is to translate the Gallina algorithm to a \ir{} program and a certificate relating their executions. This poses the following challenges:
\begin{enumerate}
  \item \textbf{Shallow function to deep program syntax.} The PikeVM is a shallowly embedded Gallina function, whereas a compiler needs a program it can inspect. We use relational compilation to construct a deeply embedded program together with a proof relating it to the source. We give a short primer on relational compilation in \autoref{sec:relational-compilation-primer}.
  \item \textbf{Choosing the right relational compilation target.} Targeting a general-purpose imperative language like Clight directly would make the relational compilation computationally expensive because of the complicated semantics. Instead, we design a custom IR \ir{} that is convenient both as a relational compilation target and as input to the Clight compiler. This IR would also make it easier to compile to other targets in the future.
  \item \textbf{Functional updates to mutation.} The source constructs new PikeVM states, while the target updates registers and data structures. We design a shallowly embedded DSL (EDSL) that encodes these updates. Then we manually reshape the source to expose state changes as named operations using this EDSL. Compilation lemmas then relate these operations to \ir{} instructions. We prove the reshaped algorithm equivalent to the original. We describe the EDSL and reshaping in \autoref{sec:functional-updates} and the compilation lemmas in \autoref{sec:pikevm-step}.
  \item \textbf{Tail recursion to a loop.} The PikeVM is a tail-recursive function that we want to compile to an IR loop. We design a new approach for relationally compiling this tail-recursive function to a loop and relate the loop's iterations to the source calls (\autoref{sec:pikevm-loop}).
  \item \textbf{Carrying properties to later compilation.} To achieve bounded representation and program-specific property transfer, we introduce a new approach where properties proved at the source level are carried through relational compilation. For that, we instrument the \ir{} semantics with instruction guards (\autoref{sec:program-guards}). Source invariants, combined with relational compilation, establish the guards for the generated PikeVM execution (\autoref{sec:relational-compilation-invariants}); our Clight compiler later uses them to justify its representation choices.
\end{enumerate}

\subsection{Primer on relational compilation}\label{sec:relational-compilation-primer}

Relational compilation is a technique to construct a compiled program by proving the existence of a program that satisfies a source-to-target correctness relation. This approach uses compilation lemmas that construct both the target syntax and its correctness certificate together, with a tactic that selects and applies the lemmas for the source constructs it recognizes~\cite{Rupicola}. For a program \var[\var{S}]{e} in language \var{S}, compiling it to language \var{T} can be stated as: $\; \exists \; \var{e}_\var{T}. \; \semname{compile}_{\var{S}\to\var{T}}\, \var{e}_\var{S} \equiv \var{e}_\var{T}$

When this theorem is proven in a constructive way, this definition contains both the compiled program (\var[\var{T}]{e}) and the correctness certificate (the full proof). This same technique can be extended to compile shallowly embedded (Gallina) programs, like so: $\; \exists \; \var{e}_\var{T}. \; \var{e}_\var{T} \; \Downarrow_{\var{T}} \; \var{v}$

Here, $\var{v}$ is a Gallina expression and $\var{e}_\var{T}$ is target syntax. Proving this goal constructs $\var{e}_\var{T}$ together with a proof that evaluating it using the semantics of $\var{T}$ produces the value of $\var{v}$. The relational compilation approach solves this goal using a set of compilation lemmas, each relating a single shallowly embedded construct to its deeply embedded counterpart, for example:
\begin{lemma}[auto\_add]
$
\forall\, \var[1]{e},\, \var[2]{e},\, \var[1]{v},\, \var[2]{v},\;
  \var[1]{e} \, \Downarrow_{\var{T}} \, \var[1]{v} \rightarrow
  \var[2]{e} \, \Downarrow_{\var{T}} \, \var[2]{v} \rightarrow
  \ircode{Add} \, \var[1]{e} \, \var[2]{e} \, \Downarrow_{\var{T}} \, \var[1]{v} \, + \, \var[2]{v}
$
\end{lemma}
This lemma states that we can compile the Gallina expression $\var[1]{v} \, + \, \var[2]{v}$ to $\ircode{Add} \, \var[1]{e} \, \var[2]{e}$ if we can compile $\var{v}_1$ to $\var[1]{e}$ and $\var{v}_2$ to $\var[2]{e}$. Then, a relational compilation goal is solved by repeatedly refining it with the correct compilation lemma, based on the construct used on the right-hand side of the $\Downarrow_{\var{T}}$.

Relational compilation~\cite{Rupicola} and similar techniques, like proof-producing translation~\cite{MYREEN_OWENS_2014,abrahamssonProofProducingSynthesisCakeML2020}, have been used at two ends of a spectrum: for compiling shallowly embedded terms to their almost identical deeply embedded counterparts (reifying the terms) or in embedding existing deeply embedded syntaxes in shallowly embedded programs. Our approach takes a middle ground between those two approaches---we codesign the deeply embedded IR (\ir{}) and the embedded DSL.

\subsection{From functional updates to \ir{} instructions}\label{sec:functional-updates}
% We phrase things in such a way that this is fairly easy
To compile functional state updates to imperative operations, we design an update EDSL and a target \ir{} together. We first expose individual updates in the functional PikeVM, then introduce the register-based \ir{} that represents their effects.

\subsubsection{State update EDSL}\label{sec:edsl}
% To expose the updates in the algorithm we define an EDSL
The existing PikeVM algorithm repeatedly produces new PikeVM states that reuse parts of the previous state. To make the compilation tractable, we expose these state constructions as a series of individual calls to update functions on the previous state. These update functions define our embedded DSL: for example, the following function (left) clears the \rocq{active} stack and replaces the following state ($\var{pvs}$) construction with an explicit update like so (right):\\
\begin{minipage}[t]{0.50\textwidth}
  \begin{minted}{coq}
Definition clear_active pvs := match pvs with
| PVS inp active best blocked seen =>
  PVS inp [] best blocked seen     end.
  \end{minted}
\end{minipage}\hfill
\begin{minipage}[t]{0.40\textwidth}
  \centering
  \begin{minted}{coq}
PVS inp [] best blocked seen
  \end{minted}
  \vfill
  $\downarrow$
  \vfill
  \begin{minted}{coq}
let/d pvs := clear_active pvs in pvs
  \end{minted}
\end{minipage}

% \begin{minted}{coq}
% Definition reset_seen pvs := match pvs with
% | PVS inp active best bs seen =>
%   PVS inp active best bs initial_seenpcs
% send.
% \end{minted}

% For a state $\var{pvs}$, clearing the active list replaces the following state construction with an explicit update:%
% \begin{multicols}{2}
% \begin{minted}{coq}
%   PVS inp [] best bs seen
% \end{minted}
% \columnbreak
% \begin{minted}{coq}
%   let/d pvs := clear_active pvs in pvs
% \end{minted}
% \end{multicols}
The \rocq{let/d} notation, taken from Rupicola~\cite{Rupicola}, acts almost exactly like a \rocq{let}, but exposes the ``continuation'' of the \rocq{let} as a function. Compilation lemmas can therefore quantify over the continuation. Importantly, phrasing state updates as a series of re-bindings to $\var{pvs}$ shadows the old $\var{pvs}$ name in the continuation, making the order of the operations important.

\subsubsection{Manual reshaping}
% We do some manual steps to do the compilation
Before we can use our compilation pipeline, we manually rewrite Linden's PikeVM algorithm definition to fit the required shape; then we prove that the results of both algorithms are the same. These rewrites are mostly syntactic; their goals are to:
\begin{itemize}[wide, topsep=2pt]
  \item Make the state updates syntactically explicit by using our update EDSL (\autoref{sec:edsl}).
  \item Flatten the control flow by removing intermediate data structures with simple manual case-of-case deforestation~\cite{deforestation}.
\end{itemize}

% We prove that the reshaped loop returns the same state as Linden’s original functional loop.
% \begin{lemma}[Equivalence of the reshaped PikeVM loop]
% \begin{align*}
% & \forall\, \var{fuel}, \var{code}, \var{pvs}.\;
%   \operatorname{pike\_vm\_loop\_dsl}\;\var{code}\;\var{pvs}\;\var{fuel}
%   \, =\, \operatorname{pike\_vm\_loop}\;\var{code}\;\var{pvs}\;\var{fuel}.
% \end{align*}
% \end{lemma}

\subsubsection{\ir{}}\label{sec:ir}
% We design an IR for relationally compiling into
The reshaped algorithm exposes individual state updates, but still constructs new immutable states. We need to compile these immutable state constructions to state mutations in the target language. To this end, we design an instruction-based IR with simple control flow for our compilation pipeline. Almost the entirety of the IR state is represented in fixed-domain typed registers. \autoref{fig:pikevm-ir-syntax} gives its syntax and \autoref{fig:pikevm-ir-semantics} gives a representative subset of the semantics rules.

The IR program consists of control flow statements with a single instruction execution statement. The control flow statements are expressive enough to encode the PikeVM algorithm, for example: supporting a bytecode-specific \C{switch} or a general-purpose \C{if} or \C{loop}. On the other hand, they are simplified to make compilation from the IR easier: \C{switch} and \C{if} take register locations as scrutinees (conditions), instead of arbitrary expressions. Instructions support all the datatype-specific operations that the PikeVM needs; they can be split as follows:
\begin{itemize}
  \item Stack instructions, like $\ircode{Iclear}$ or $\ircode{Ipush}$, modify the stack in the given register.
  \item Seen set operations, like $\ircode{Iclear\_seen}$, interact with the seen set in the given register.
  \item Bytecode instructions, like $\ircode{Iget\_bc\_tag}$ and $\ircode{Iget\_fork1}$, access the bytecode tag or specific payload at a program counter location.
  \item Character-matching operations, like $\ircode{Iget\_check\_char}$ and $\ircode{Iget\_check\_anchor}$, check the current input location against the character descriptor or anchor.
\end{itemize}

The semantics of the IR is defined in a small-step style and have explicit continuations. This makes the correctness of compilation to Clight easier to phrase, since Clight semantics are also defined in this style~\cite{Blazy_2024}. An IR program operates on a fixed set of typed registers and combines instructions using sequencing, conditionals, switches, and loops. Instructions manipulate PikeVM values such as threads, stacks, and seen sets. The \ir{} state also stores the input and bytecode, which remain fixed during execution. The \ir{} semantics uses a state with the following contents:
\begin{minted}{coq}
Record state := mkstate { i: string; code: list bytecode; regs: gmap regvar reg_value }.
\end{minted}
The state consists of static data (the input string, the PikeVM bytecode), and dynamic data that is contained in the typed registers.
An IR execution configuration consists of the current state, program, and continuation. The continuation records what remains to execute: for example, a sequence saves its second statement while executing its first, and a loop saves its body so that execution can return to it. An IR step $\irstep$ goes from a configuration to a configuration. For instruction evaluation, $\var{st} \irinstep{i}{bool} \var{st}'$ and $\var{st} \irinstep{i}{stack} \var{st}'$ denote that the boolean or stack instruction $i$ steps from an old state $\var{st}$ to a new one $\var{st}'$. We write $\irlookup{\var{st}}{r}$ for register lookup, $\irupdate{\var{st}}{r}{v}$ for a state with register $r$ updated to $v$, and $\irdelete{\var{st}}{r}$ for a state with register $r$ deleted.

The semantics rules in \autoref{fig:pikevm-ir-semantics} do the following: \ircode{Iset\_B} assigns a boolean constant to a boolean register, while \ircode{Ipush} moves a thread from a thread register onto a stack, only if its length is less than \semname{stack\_capacity}. The control-flow rules use continuations to resume a sequence or repeat a loop.

% However, no existing relational compiler has targeted these types of semantics before. Additionally, it makes the novel support for compiling tail-recursive functions to loops easier to phrase.

\begin{figure}[tp]
  \centering
  \footnotesize
  \textbf{Typed registers}
  {\setlength{\arraycolsep}{3pt}
  \[
  \begin{array}{@{}llll@{}}
    b \in \mathsf{boolvar} = \{\ircode{B1},\ircode{B2}\}
      & t \in \mathsf{threadvar} = \{\ircode{T1},\ircode{T2},\ircode{T3}\}
      & \ell \in \mathsf{labelvar} = \{\ircode{L1},\ircode{L2}\}
      & s \in \mathsf{stackvar} = \{\ircode{STK1},\ircode{STK2}\} \\
    r \in \mathsf{seenvar} = \{\ircode{SEEN1}\}
      & f \in \mathsf{leafvar} = \{\ircode{LEAF1}\}
      & x \in \mathsf{idxvar} = \{\ircode{I1},\ircode{I2}\}
      & \tau \in \mathsf{bctagvar} = \{\ircode{BCTAG1}\} \\
    g \in \mathsf{gidvar} = \{\ircode{GID1},\ircode{GID2}\}
      & G \in \mathsf{gidlvar} = \{\ircode{GIDL1}\}
      & a \in \mathsf{anchorvar} = \{\ircode{A1}\}
      & c \in \mathsf{cdvar} = \{\ircode{CD1}\} \\
    %% \pi \in \mathsf{prefixvar} = \{\ircode{PR1}\}
      & v \in \mathsf{bool}
      & n \in \mathbb{N}
  \end{array}
  \]}
  \textbf{Instructions}
  \[
  \begin{array}{@{}rcl@{}}
    i & ::= & \ircode{Iget\_bc\_tag}\ b\ \ell\ \tau
      \mid \ircode{Iget\_jmp}\ \ell\ \ell'
      \mid \ircode{Iget\_fork1}\ \ell\ \ell'
      \mid \ircode{Iget\_fork2}\ \ell\ \ell'
      \mid \ircode{Iget\_endloop}\ \ell\ \ell'
      \mid \ircode{Iget\_gid}\ \ell\ g \\
    & \mid & \ircode{Iget\_gidl}\ \ell\ G
      \mid \ircode{Iget\_anchor}\ \ell\ a
      \mid \ircode{Iget\_cd}\ \ell\ c
      \mid \ircode{Iget\_i\_length}\ x
      \mid \ircode{Ilt}\ b\ x\ x'
      \mid \ircode{Iinc}\ x
      \mid \ircode{Icopy\_idx\_reg}\ x\ x' \\
    & \mid & \ircode{Iget\_check\_char}\ b\ c\ x
      \mid \ircode{Iget\_check\_anchor}\ b\ a\ x
      \mid \ircode{Iadd}\ x\ \pi
      \mid \ircode{Inon\_empty}\ t\ b
      \mid \ircode{Iget\_pc}\ t\ \ell \\
    & \mid & \ircode{Iget\_loopbool}\ b\ t
      \mid \ircode{Icopy\_thread}\ t\ t'
      \mid \ircode{Iset\_pc}\ t\ \ell
      \mid \ircode{Iset\_pc\_const}\ t\ n
      \mid \ircode{Iincr\_pc}\ t
      \mid \ircode{Iset\_loopbool}\ t\ v \\
    & \mid & \ircode{Icreate\_init}\ t
      \mid \ircode{Iopen\_gm}\ t\ g\ x
      \mid \ircode{Iclose\_gm}\ t\ g\ x
      \mid \ircode{Ireset\_gm}\ t\ G
      \mid \ircode{Iempty}\ b\ s
      \mid \ircode{Iclear}\ s
      \mid \ircode{Imove}\ s\ s'
      \mid \ircode{Ipush}\ t\ s \\
    & \mid & \ircode{Ipop}\ s\ t
      \mid \ircode{Iset\_B}\ b\ v
      \mid \ircode{Iset\_leaf}\ f\ x\ t
      \mid \ircode{Iget\_seen}\ b\ r\ t
      \mid \ircode{Iset\_seen}\ r\ t
      \mid \ircode{Iclear\_seen}\ r
      %% \mid \ircode{Iprefix\_exists}\ b\ \pi \\
    %% & \mid & \ircode{Iprefix\_is\_zero}\ b\ \pi
    %%   \mid \ircode{Iprefix\_decrease}\ \pi
    %%   \mid \ircode{Iprefix\_remove}\ \pi
    %%   \mid \ircode{Iprefix\_set\_str\_search}\ \pi\ x
  \end{array}
  \]
  \textbf{Programs}
  {\setlength{\arraycolsep}{3pt}
  \[
  \begin{array}{@{}rcl@{}}
    p & ::= \ircode{Instr}\ i
      \mid \ircode{Seq}\ p\ p'
      \mid \ircode{Skip}
      \mid \ircode{Break}
      \mid \ircode{If}\ b\ p\ p'
      \mid \ircode{SwitchBC}\ \tau\ [p_0,\ldots,p_k]
      \mid \ircode{SwitchPC}\ \ell\ [p_0,\ldots,p_k]\ p_{\mathrm{default}}
      \mid \ircode{Loop}\ p
  \end{array}
  \]}
  \caption{Syntax of \ir{}}
  \label{fig:pikevm-ir-syntax}
\end{figure}

\begin{figure}
  \centering
  {\footnotesize
  \[
  \begin{array}{c@{\qquad}c}
  \dfrac{}{\var{st} \irinstep{\ircode{Iset\_B}\;\var{br}\;v}{bool}
    \irupdate[bool]{\var{st}}{\var{br}}{v}}
  \;\textsc{Set-B} &
  \dfrac{
    \begin{gathered}
      \irlookup[thread]{\var{st}}{\var{tr}} = \irconst{Some}(t) \quad
      \irlookup[stack]{\var{st}}{\var{sr}} = \irconst{Some}(\var{stk}) \\
      \irlength\;\var{stk} < \ircapacity
    \end{gathered}
  }{
    \var{st} \irinstep{\ircode{Ipush}\;\var{tr}\;\var{sr}}{stack}
    (\irdelete[thread]{\irupdate[stack]{\var{st}}{\var{sr}}{t :: \var{stk}}}
      {\var{tr}})
  }\;\textsc{Push-Some}
  \end{array}
  \]
  }
  {\footnotesize
  \[
  \begin{array}{c@{\qquad}c}
    \dfrac{}{(\var{st},\ircode{Seq}\;p_1\;p_2,k) \irstep
      (\var{st},p_1,\ircode{Kseq}\;p_2\;k)}\;\textsc{Seq}
    &
    \dfrac{}{(\var{st},\ircode{Skip},\ircode{Kseq}\;p\;k) \irstep
      (\var{st},p,k)}\;\textsc{Skip-Seq}
    \\[1.5em]
    \dfrac{}{(\var{st},\ircode{Loop}\;p,k) \irstep
      (\var{st},p,\ircode{KLoop}\;p\;k)}\;\textsc{Loop}
    &
    \dfrac{}{(\var{st},\ircode{Skip},\ircode{KLoop}\;p\;k) \irstep
      (\var{st},\ircode{Loop}\;p,k)}\;\textsc{Skip-Loop}
  \end{array}
  \]
  }
  \caption{Selected instruction and control-flow semantics rules of \ir{}}
  \label{fig:pikevm-ir-semantics}
\end{figure}

\subsection{Compiling a PikeVM step}\label{sec:pikevm-step}
% We use relational compilation in this setting and it just works
We split the relational compilation of the PikeVM into two parts: we first relationally compile the step, then the loop. For the step relational compilation, we need the following components:

\begin{enumerate}
  \item A relation between the source and target programs (akin to $\equiv$ in \autoref{sec:relational-compilation-primer}).
  \item Compilation lemmas phrased in terms of this relation.
  \item A compiler meta-program that applies the correct automation lemmas.
  % \item An automation that solves side conditions generated by relational compilation: a set of lemmas and a meta-program that applies them appropriately.
  \item The final relational compilation theorem statement with its proof (using the meta-compiler).
\end{enumerate}

\subsubsection{State relation}
Compared to the primer of~\autoref{sec:relational-compilation-primer}, \ir{} is not an expression-based language, so relational compilation cannot be phrased in terms of reducing to the same value. Instead, similarly to compiler simulation proofs, we define a relation ($\staterel{\var{pvs}}\var{st}$) between the logical (Gallina) state $\var{pvs}$ and the \ir{} state $\var{st}$.
For $\var{pvs} = \irconst{PVS}\;\var{inp}\;\var{active}\;\var{best}\;\var{blocked}\;\var{seen}$, the relation states:

\begin{align*}
& \staterel{\var{pvs}}\var{st} \triangleq
  \irlookup[idx]{\var{st}}{\ircode{IDX}} = \semname{idx}(\var{inp}) \;\land\;
  \var{st}.\semname{inp} \inprepr \var{inp} \;\land\; \\
&\quad \irlookup[thread]{\var{st}}{\ircode{CURR}} = \operatorname{head}(\var{active}) \;\land\;
  \irlookup[stack]{\var{st}}{\ircode{ACTIVE}} = \operatorname{tail}(\var{active}) \;\land\; \\
&\quad \irlookup[stack]{\var{st}}{\ircode{BLOCKED}} = \operatorname{rev}(\var{blocked}) \;\land\;
  \irlookup[leaf]{\var{st}}{\ircode{BEST}} = \var{best} \;\land\;
  \irlookup[seen]{\var{st}}{\ircode{SEENPC}} \seenrepr \var{seen}
\end{align*}
One optimization that we do is mapping the active threads stack to keep the head in a separate $\ircode{CURR}$ thread register and the tail in an $\ircode{ACTIVE}$ stack register. Since most of the operations on the stack manipulate the head, it makes it easier to compile these operations efficiently.

\subsubsection{Compilation lemmas}\label{sec:compilation-lemmas}
Using this relation, we phrase and prove the compilation lemmas, relating supported Gallina constructs to their IR counterparts. Compilation lemmas and relational compilation are more naturally phrased in big-step style; for that we define the following notation:
\begin{align*}
& \irassert{\var{st}}\; \irrun{\var[\IR]{p}}{\var{k}}{\var[1]{k}}\; \irassert{\var{Q}}\, \triangleq\, \exists\, \var{st}_1,\; (\var{st},\, \var[\IR]{p},\, \var{k}) \irsteps (\var{st}_1,\, \ircode{Skip},\, \var[1]{k})\; \wedge\; \var{Q}\, \var{st}_1.
\end{align*}
This notation reads that starting from a state $\var{st}$ and a program $\var[\IR]{p}$, we can step in zero or more steps to a configuration with a new state $\var{st}_1$, a program $\ircode{Skip}$, and a new continuation $\var[1]{k}$, and $\var{Q}\, \var{st}_1$ holds. When $\var[1]{k}\, =\, \var{k}$ then these steps have to execute the entirety of $\var[\IR]{p}$.

The compilation lemmas are divided into two types: ones that compile control flow (for example see \autoref{sec:stack-match-compilation-lemma}) and ones that compile the EDSL update statements, like so:

\begin{lemma}[Compiling \semname{clear\_active}]
\[
\dfrac{
  \begin{gathered}
  |\var{active}| \le \ircapacity \quad
  \staterel{\var{pvs}}\var{st} \quad
  \var{pvs} = \irconst{PVS}\;\var{inp}\;\var{active}\;\var{best}\;\var{blocked}\;\var{seen} \\
  \forall\,\var{pvs}_1.\; (\var{pvs}_1 = \semname{clear\_active}\;\var{pvs}) \implies
  \irassert{\irupdate[stack]{\irdelete[thread]{\var{st}}{\ircode{CURR}}}{\ircode{ACTIVE}}{[]}}\;
  \irrun{\var{f}_{\IR}}{k}{k}\;
  \irassert{\var{R}\;(\var{f}\;\var{pvs}_1)}
  \end{gathered}
}{
  \begin{gathered}
  \irassert{\var{st}}\;
  \irrun{\begin{aligned}
    &\ircode{Seq}\;(\ircode{Instr}\;(\ircode{push}\;\ircode{CURR}\;\ircode{ACTIVE})) \\[-0.5ex]
    &\;(\ircode{Seq}\;(\ircode{Instr}\;(\ircode{clear}\;\ircode{ACTIVE})) \\[-0.5ex]
    &\quad \var{f}_{\IR})
  \end{aligned}}{k}{k}\;
  \irassert{\begin{aligned}
    \var{R}\;(&\mrocq{let/d}\;\var{pvs} := \semname{clear\_active}\;\var{pvs} \\[-0.5ex]
    &\mrocq{in}\;\var{f}\;\var{pvs})
  \end{aligned}}
  \end{gathered}
}
\]
\end{lemma}
This lemma compiles the $\semname{clear\_active}$ update introduced above, followed by an arbitrary continuation $\var{f}$. The active list is represented by its head in $\ircode{CURR}$ and its tail in $\ircode{ACTIVE}$. Pushing $\ircode{CURR}$ onto $\ircode{ACTIVE}$ empties the thread register; clearing $\ircode{ACTIVE}$ then removes the whole list. The last premise compiles $\var{f}$ to $\var{f}_{\IR}$ from the updated state.
Given these lemmas, to automate relational compilation, we define a relational compiler meta-program that syntactically applies the appropriate compilation lemma, based on the postcondition of the current goal.

% Intuitively, it is a meta-program of the following shape:
% \begin{minted}{coq}
% Ltac2 compile := match! goal with
%   | [ |- ... ] => eapply compilation_lemma_1
%   | [ |- ... ] => eapply compilation_lemma_2
%   ... end.
% \end{minted}

% \myparagraph{Side-condition solving}

% Compilation lemmas also produce side conditions about the current state. For example, \rocq{auto_clear_active} requires the active threads to fit within the configured stack capacity. The relational compiler solves common obligations, such as register and bytecode lookups, using the state relation. It also provides a hook for algorithm-specific solvers: for PikeVM, we extend it with arithmetic for stack-capacity conditions and with rules that use the ghost-guard premise when compiling a seen-set clear. The invariant facts themselves are proved separately.

% The following extension tries the PikeVM-specific stack solver before falling back to the previous solver:
% \begin{minted}{coq}
% Ltac2 Set rc_sides as old := fun () =>
%   Control.plus (fun () => ltac1:(rc_stack_ok_side))
%                (fun _ => old ()).
% \end{minted}

\subsubsection{Relational compilation statement and proof}
With all the components above, we can state and prove the relational compilation theorem for the PikeVM step function.
\begin{theorem}[Derivation of the \ir{} PikeVM step]
\begin{align*}
& \exists\, \var{pikevm\_step}_{\IR},\; \forall\, \var{code},\, \var{st},\, \var{pvs},\, \var{k},\, \var{k}_1,\, \var{f},\, \var{f}_{\IR}.\; \staterel{(\var{code},\, \var{pvs})}\var{st} \implies \\
& \; (\forall\, \var{st}_1,\, \var{pvs}_1.\; \var{pvs}_1 = \semname{pikevm\_step}\;\var{code}\;\var{pvs} \implies \\
& \qquad \staterel{(\var{code},\, \var{pvs}_1)}\var{st}_1 \implies \irassert{\var{st}}\; \irrun{\var{f}_{\IR}}{\var{k}}{\var{k}_1}\; \irassert{
  \staterel{(\var{code},\, \var{f}\, \var{pvs}_1)}
  }
) \implies \\
& \quad \irassert{\var{st}}\; \irrun{\var{pikevm\_step}_{\IR}}{\var{k}}{\var{k}_1}\; \irassert{
  \staterel{(\var{code},\, \mrocq{let/d}\;\var{pvs} := \semname{pikevm\_step}\;\var{pvs}\; \mrocq{in}\;f\;\var{pvs})}
  }
\end{align*}
\end{theorem}

This statement means that we can compile a \rocq{let/d} assignment with a call to \semname{pikevm\_step} on the right-hand side and an arbitrary continuation expression \var{f} to some code sequenced with continuation \ir{} code \var[\IR]{f}, provided we can compile the continuation from the represented result. The step also requires stack-capacity and ghost-guard premises and describes its ghost-state effect; we explain these obligations in~\autoref{sec:program-guards}. Here we write $\staterel{\var{pvs}}$ to mean the resulting (implicit) PIR state is related to logical state $\var{pvs}$. This certificate compiles the PikeVM step, not the loop.

%\todo{issue: this is the first time we see the word ghost! I know we say see below, but I think that's not clear enough}

\subsection{Compiling the PikeVM loop}\label{sec:pikevm-loop}
% We have this new thing where we can compile tail recursion to loops: here's how
The main loop of the PikeVM is a simple tail-recursive function structurally decreasing on fuel. Previous work has shown how to compile loop combinators to loops~\cite{Rupicola} or recursive functions to general recursion~\cite{imp_bootstrap}. We show how to combine both approaches to compile tail recursion to loops. We use Linden's existing PikeVM termination proof and the following approach:

\myparagraph{Entering the loop} is done by first introducing proof-level recursion using the \rocq{fix} tactic, which adds an arbitrary induction hypothesis to the goal. We then use the following compilation lemma:
\begin{lemma}[Entering a loop]
\(
\dfrac{
  R\;a\;\var{st} \qquad
  \forall\,\var{st}_0.\; R\;a\;\var{st}_0 \implies
  \irassert{\var{st}_0}\;
  \irrun{\var{body}}{\ircode{KLoop}\;\var{body}\;k}{k}\;\irassert{Q}
}{
  \irassert{\var{st}}\;
  \irrun{\ircode{Loop}\;\var{body}}{k}{k}\;\irassert{Q}
}
\)
\end{lemma}
This says that we can compile a program to a \ircode{Loop} when we can compile the loop's body with the loop continuation. Importantly, this also refines the existential variable (hole) for the program in the induction hypothesis to be a loop. The relational compilation then proceeds normally.

\myparagraph{A recursive call} can be compiled by using another of our new lemmas:
\begin{lemma}[Continuing a loop]
\(
\dfrac{
  R\;a_{\var{next}}\;\var{st} \qquad
  \forall\,\var{st}_0.\; R\;a_{\var{next}}\;\var{st}_0 \implies
  \irassert{\var{st}_0}\;
  \irrun{\ircode{Loop}\;\var{body}}{k}{k}\;\irassert{Q}
}{
  \irassert{\var{st}}\;
  \irrun{\ircode{Skip}}{\ircode{KLoop}\;\var{body}\;k}{k}\;\irassert{Q}
}
\)
\end{lemma}
This says that we can compile an expression to a skip if the current continuation is a \ircode{KLoop} and there is a premise in the goal that can compile a \ircode{Loop} with the same $\var{body}$ and continuation \var{k}.

\myparagraph{Ending execution} with no recursive call requires this new lemma:
\begin{lemma}[Exiting a loop]
\(
\dfrac{
  R\;a_{\var{final}}\;\var{st}
}{
  \irassert{\var{st}}\;
  \irrun{\ircode{Break}}{\ircode{KLoop}\;\var{body}\;k}{k}\;
  \irassert{R\;a_{\var{final}}}
}
\)
\end{lemma}
This lemma is applied when the continuation is a \ircode{KLoop}. It has almost the same phrasing as the compilation lemma for \ircode{Skip}; it says that if the current state already satisfies the end relation and the continuation is a loop, we can compile the current term to a \ircode{Break}.

\subsection{Invariant-carrying relational compilation}\label{sec:relational-compilation-invariants}

In the final low-level code, we would like to represent stacks as fixed-size arrays, necessitating representation bounds to justify that our arrays always are big enough.
To this end, we parametrize the \ir{} semantics by a \semname{stack\_capacity} parameter. Then, to guarantee the safety of stack operations, we instrument the semantics rules that increase the stack size (\ircode{Ipush} and \ircode{Imove}) with guards that guarantee that the updated stacks will not go over their capacities. The later compilation phase then uses these guards to ensure that the emitted stack instruction code does not write out of bounds.

At the time of relational compilation, these guards now have to be proved. Doing complex proofs during relational compilation can cripple its scalability, so we try to decouple proving complicated side-properties from the main relational compilation proof.
To this end, we use a novel technique to carry a traditional invariant through relational compilation.
Concretely: we add to the relational compilation of the loop a (forall quantified) property \rocq{Inv: algorithm_state -> state -> Prop}. We then require that this property holds for the initial states, that it is an invariant (for PikeVM that it holds at \rocq{pikevm_step @\var{pvs}@}), and that the invariant implies a property $G$ which comprises all guards required by the algorithm.
Finally, we also premise the relational compilation of the step with $G$. This way, in the relational compilation of the step, we can trivially recover the guards from $G$, and the only addition needed by the relational compilation is a new tactic using the side condition hook that proves each of the guards, given $G$; the main proof of invariant preservation and of the invariant satisfying $G$ is completed separately and used to discharge relational compilation certificate premises later.

\subsection{Instrumenting program-specific properties in the semantics}\label{sec:program-guards}
% We came up with a way to parametrize the semantics to carry proof obligations
Some representation choices might require specific properties of the compiled program.
As seen in~\autoref{sec:goals}, an efficient implementation of the seen-set requires a bound on the number of seen-set clears.
Here we present our new method to prove such a property on the Gallina source program and carry it to the execution of the corresponding \ir{}. The step certificate establishes guards at intermediate instructions from its premises, and the loop certificate uses separately proved invariant initialization and preservation facts to supply those premises.
The key insight here is that we can generalize the approach used for enforcing fixed guards, like the stack capacity guard explained before, in a way that would allow us to instrument almost arbitrary guards on the \ir{} semantics, without changing its definition.
Concretely, we parametrize \ir{} semantics with a record containing the following three fields:
\begin{minted}{coq}
ghost_state_type: Type;       ghost_guard: ghost_state_type -> instruction -> Prop;
ghost_state_update: instruction -> ghost_state_type -> ghost_state_type;
\end{minted}
These are the ghost state type, a ghost state update function for an instruction, and a guard for an instruction. Then we make the following changes to the semantics of \ir{}:
\begin{itemize}
  \item We add \rocq{ghost_data: ghost_state_type} to the IR state
  \item We instrument the instruction execution rule to assert the ghost guard and update the \semname{ghost\_data} afterwards.
  \[
  \dfrac{
    \var{st} \irinstep{\var{i}}{} \var[1]{st}
    \qquad
    \newadd{\semname{ghost\_guard}(\var{st}.\semname{ghost\_data},i)}
  }{
    \begin{gathered}
      (\var{st},\ircode{Instr}\;i,k) \irstep
      (\var[1]{st}\newadd{[\semname{ghost\_data} :=
      \semname{ghost\_state\_update}(i,\var{st}.\semname{ghost\_data})]},
        \ircode{Skip},k)
    \end{gathered}
  }\;\textsc{Instr}
  \]
\end{itemize}

Using this setup, instrumenting an obligation $P$ for execution of instruction $\var{i}$ is done by defining these parameters in such a way that: $\semname{ghost\_guard}(\var{st}.\semname{ghost\_data}, \var{i}) \implies P$. Then, the last step is to satisfy these guards during relational compilation. We do so by using the same invariant-based methodology as described in \autoref{sec:relational-compilation-invariants}. We use this mechanism to carry additional safety properties required by the generation-based seen set implementation (\autoref{sec:seen-generation}).

\subsection{Result: \ir{} program for the PikeVM and its correctness certificate}

Combining the generation-specific relational compilation certificate with Linden’s termination theorem and the external proofs of invariant preservation gives the following IR correctness.
\begin{theorem}[Derivation of the \ir{} PikeVM program]
\begin{align*}
& \exists\, \var{pikevm}_{\IR},\; \forall\, \var{code},\, \var{s} \in \Sigma^{*},\, \var{st}.\; \length{\var{s}}\, <\, \mathsf{MAX\_INT}\, \implies\, \staterel{(\var{code},\, \semname{init\_state}\, \var{s})}\var{st}\, \implies \\
& \quad \irassert{\var{st}}\; \irrun{\var{pikevm}_{\IR}}{\ircode{Kstop}}{\ircode{Kstop}}\; \irassert{
  \staterel{(\var{code},\, \semname{pikevm}\, \var{code}\, (\semname{init\_state}\, \var{s}))}
  }
\end{align*}
\end{theorem}
This statement means that we can derive a compiled program $\var{pikevm}_{\IR}$ such that given bytecode $\var{code}$ and input string $\var{s}$, if a \ir{} state $\var{st}$ is initially related to the initial logical PikeVM state, then executing $\var{pikevm}_{\IR}$ in the context $\var{st}$ executes to a \ir{} state that is related to the resulting logical state of the Gallina definition $\semname{pikevm}$ with the same arguments.

%% file: chapters/compilation_to_clight.tex
The previous section derives an \ir{} PikeVM together with a proof that it executes correctly. The next step is to compile that program to Clight~\cite{Clight09}, a subset of C defined in CompCert. The central objective is to obtain efficient, adaptable code without tying the compilation proof to one host engine or one data structure representation. We distill three main challenges based on this goal:
\begin{enumerate}
  \item \textbf{Lowering instructions and control flow.} The compiler must turn \ir{} instructions and control flow into Clight statements. This translation is largely straightforward: the \ir{} was designed with this translation in mind and uses simple operations and continuation-based semantics similar to Clight's~\cite{Blazy_2024}.
  \item \textbf{Supporting different representations.}
As explained in~\autoref{sec:goals}, our generated code should accommodate multiple implementations of templated components, to allow integration in different host engines and various data-structure tradeoffs.
We specify templated components with \textit{contracts}, expressed in CompCert's separation assertions.
For these components, the compiler proof relies only on the contracts.
Runtime functions can be supplied by verified Clight implementations or trusted external implementations. A seen-set implementation instead supplies inline code that must satisfy the seen-set contracts. We develop the templated components in \autoref{sec:contract-based-runtime-interfaces} and give verified implementations in \autoref{sec:concrete-representations}.
  \item \textbf{Exploiting algorithm-specific properties.} In \autoref{sec:program-guards} we showed how we instrument the \ir{} semantics to carry proofs of algorithm-specific properties. The compiler proof must then use the guards to justify the correctness of certain low-level operations. This separates a reusable compiler from proofs of properties specific to the compiled algorithm. The generation-based seen-set example is developed in \autoref{sec:seen-generation}.
\end{enumerate}

We used AI tools to assist with writing our Clight compiler's proofs and implementation; see \autoref{sec:ai-use}.

\subsection{Lowering to Clight}

We choose Clight as our target. Clight is a large subset of C defined in CompCert that can be printed to regular C syntax, with formal semantics that lets us relate the generated code to the \ir{} program. In contrast to the full C language, its semantics is \textit{determinate}; together with \textit{receptiveness} of \ir{}, this lets us derive the backward simulation we need from a simpler forward simulation~\cite{Leroy_2009}.

An IR state stores values in a fixed set of typed registers, together with the bytecode and input string. The compiler maps each register to a fixed Clight temporary variable. Bytecode and input are represented in memory and accessed through the representations and runtime operations described below.
The compiler recursively translates IR programs into Clight statements. Most control-flow constructs translate directly, while instructions translate according to the representations of the data they manipulate. Switches need special treatment: a \ir{} \C{break} inside a \C{switch} exits the enclosing loop, but a Clight \C{break} would exit only the \C{switch}. This semantics of \C{break} in the IR makes it easier for us to relationally compile into \ir{} at the cost of a more complex translation here. We therefore generate a Clight \C{switch} with each branch being only a \C{goto} that dispatches to labelled branch code outside the switch. This way, a \C{break} in a branch exits the loop. The labels are placed inside a nested conditional which naturally relates the \ir{} and Clight continuations.

As explained above, the compiler fixes the representations of some types, like threads or stacks. Operations on other types, such as group maps and characters, compile to calls to selected runtime functions. Seen-set operations use a selected implementation whose code is emitted inline.

For example, the \semname{clear\_active} compilation lemma (defined in \autoref{sec:compilation-lemmas}) uses \ircode{Ipush} \ircode{CURR} \ircode{ACTIVE} before clearing the stack. Here \ircode{CURR} names \ircode{T1} and \ircode{ACTIVE} names \ircode{STK1}. A thread stack is represented as an array with a current length and a fixed capacity, so this push compiles as follows:

\begin{minipage}[t]{0.32\textwidth}
  \textbf{IR}
  \begin{minted}{coq}
Ipush T1 STK1
  \end{minted}
\end{minipage}\hfill
\begin{minipage}[t]{0.64\textwidth}
  \textbf{Generated Clight, as C}
  \begin{minted}{C}
if (T1 != NULL) {
  STK1->data[STK1->current] = T1;
  STK1->current = STK1->current + 1;
  T1 = NULL;   }
  \end{minted}
\end{minipage}

A push moves a present thread from the register to the stack and empties the register to prevent aliasing; an empty register leaves the stack unchanged. The generated array access has no dynamic capacity check. Instead, the \ircode{Ipush} \ir{} semantics requires \rocq{List.length @\var{stk}@ < stack_capacity} before a push can execute. As explained in \autoref{sec:relational-compilation}, the PikeVM stack invariant and relational compilation proof establish this condition. The Clight simulation uses the guard to justify the access; the guard alone does not prove that an arbitrary \ir{} program can progress.

\subsection{Templated components}\label{sec:contract-based-runtime-interfaces}

The preceding lowering handles operations whose representations the compiler fixes. We now turn to templated components, which comprise both runtime functions and seen-set implementations.
Runtime functions cover operations such as: character access, character and anchor checks, string search (see \autoref{sec:prefix}), capture-group maps, object allocation and deallocation. The seen-set API covers tests, insertions, and resets of seen sets. The compiler emits function calls for the runtime functions and inline code for seen-set operations.

%% The compiler proof assumes that the templated component contracts are satisfied. For a verified Clight implementation, we prove its body satisfies the contract under its stated dependencies; for an assumed external implementation, satisfaction remains an assumption. A seen set implementation instead supplies proofs for the expressions and statements it emits. These templated components let us change a representation without repeating the compiler simulation.

For their contracts, CompCert conveniently defines separation assertions to reason about disjoint parts of the memory.
We reuse these assertions to define the templated component contracts, describing the resources an operation needs and returns.
An assertion describes a part of memory owned by a piece of code; \rocq{@\var{P}@ ** @\var{Q}@} says that the memory can be split into disjoint parts satisfying \var{P} and \var{Q}.
An arbitrary disjoint \emph{frame} describes the rest of memory, which the operation must preserve. This lets the compiler apply a small contract within the larger matcher state.

\subsubsection{Runtime functions (link-time)}
% We came up with a cool way to make an abstraction for potentially dischargeable functions
Runtime function contracts specify the function name, signature, and behavior. Consider reading a character from an input that the host engine represents in memory. The compiler need not know that representation: it calls the runtime function \rocq{char_at} and relies on its contract, which has the following simplified shape:
\begin{minted}{coq}
Definition spec: fn_spec := {| spec_id := "char_at";
  spec_args := [inptype; inttype]; spec_result := inttype;
  spec_contract_pre := fun '(inp, ptr, idx, ch) args =>
    pure(args = [ptr; Vint32_of_nat idx] /\ nth_error inp idx = Some ch) ** input_repr inp ptr;
  spec_contract_post := fun '(inp, ptr, _, ch) _ v m mf owned =>
    v = Vint_of_char ch /\ owned = input_repr inp ptr  |}.
\end{minted}
It specifies a runtime function called \rocq{"char_at"} that takes an input type and an \C{int}, and returns an \C{int}. Given as arguments an index $\var{idx}$ and a pointer that represents some input $\var{inp}$ in memory (that we own), if the character at index $\var{idx}$ in input $\var{inp}$ is $\var{ch}$ then the result of the function is the numeric value of $\var{ch}$ and the owned memory stays the same: \rocq{input_repr @\var{inp}@ @\var{ptr}@}.

We define what it means to satisfy a runtime function contract in terms of CompCert function evaluation rules, like so:
\begin{minted}{coq}
Definition satisfies (ge: genv)(fd: fundef)(c: fn_spec) :=
  forall x args R m, m |= c.(spec_contract_pre) x args ** R ->
    exists t m1 res owned,
      Clight2.eval_funcall ge m fd args t m1 res /\
      c.(spec_contract_post) x args t res m m1 owned /\ m1 |= owned ** R.
\end{minted}

\subsubsection{Seen-set API (compile-time)}

The seen-set API provides a similar abstraction to runtime functions: it allows phrasing the simulation proof of the compiler without fixing the seen set representation and implementation. The main difference is that the seen-set API specifies statement executions instead of function calls---the implementation of a seen set is realised by defining statements that implement its operations (\rocq{get}, \rocq{set}, \rocq{clear}) and proving that these statements satisfy the API contracts. Our Clight compiler emits these statements inline.

\subsection{Using program-specific properties}\label{sec:seen-generation}

%% As mentioned before, we want the compiler to be able to use some program-specific properties to be able to use better representations for certain datatypes. Concretely, we would like to be able to add guards on certain Clight operations that ensure some ``safety'' properties before an operation, for example: using generation-based seen set implementations we would like to make sure that the generation value won't overflow before a \rocq{clear}.

In \autoref{sec:program-guards} we showed how we parametrized our \ir{} semantics to allow instrumenting very similar guards. In the Clight compiler's case, however, we don't control the target semantics---Clight is defined upstream in CompCert. Here is where our templated component design helps---we move these requirements to the seen-set API. We add ghost data, a ghost update, and a ghost guard condition (akin to the ones from \autoref{sec:program-guards}), and modify each seen set contract to include the appropriate instrumentation of the update and guard. This setup naturally combines with techniques described in \autoref{sec:relational-compilation} for proving and carrying program-specific properties.

\subsection{Certified templated component implementations}\label{sec:concrete-representations}

Templated components allow many implementations. We now describe our Clight implementations for seen sets, capture groups, inputs, character descriptors, and allocation. Each one is defined in Rocq, along with a proof that it satisfies the relevant contract under its stated dependencies.

\subsubsection{Seen-set representations}

In addition to the generation-based implementation described in~\autoref{sec:goals}, we provide an implementation of a seen-set that represents each (pc, loop condition) pair independently. The implementation is based on a bitset---it allocates an array of 32-bit integers that are interpreted bit-by-bit: \C{0} as unseen and \C{1} as seen.
This implementation illustrates the benefit of the interface: each supplies its own code and correctness proofs, while the compiler simulation is reused. The bitset offers lower storage use, but clears the set by traversing its storage.
The generation-based implementation described in the previous subsection instead uses a generation timestamp per pair to support constant-time reset, but needs a safety proof.

\subsubsection{Fixed-size group map representation}

A capture-group map records the captured input positions for each capture group matched by a thread. Our verified implementation represents the map as an array indexed by group ID. Before executing the matcher body, the wrapper scans the bytecode for IDs in open, close, and reset instructions and computes a capacity bound greater than each of them. A separate bytecode well-formedness condition requires the IDs to fit in the target integer representation; it is part of the compiler state invariant. The scan bound and that invariant let the compiler proof justify direct array accesses when those instructions execute.
% Other group-map representations could be used by providing implementations that satisfy the same contracts.

\subsubsection{Input representation}

The derived code accesses the input through the \rocq{char_at} runtime function, which does not require one fixed input representation. We provide Clight character readers for arrays of 8-bit and 16-bit values. Each reader loads an element at the supplied index; its Rocq proof shows that the load returns the character required by the contract, using the representation predicate for that element width.

\subsubsection{Character descriptor representations}

Character descriptors describe the characters that a bytecode instruction can consume. We provide two verified representations: a flat list of positive ranges, and a tree of literals, ranges, unions, and complements---almost a one-to-one translation of the Rocq representation of character descriptors from Linden.

\subsubsection{Allocations and deallocations of objects}

The largest group of runtime functions consists of those that perform allocation and deallocation for all heap-allocated object types: stacks, threads, leaves, group maps, and seen sets. We provide verified implementations for all of these functions that use CompCert's axiomatized \C{malloc} and \C{free} external functions.

\subsubsection{Prefix acceleration}
\label{sec:prefix}

To consider all possible input positions where a match could start, the PikeVM creates a new starting thread, at label 0, for each position of the input.
When a regex begins with some prefix (for instance, \texttt{abc*} must start with "ab"), the Linden PikeVM model comes with a standard optimization, \textit{prefix acceleration}, that calls a substring search function on that prefix to discard input positions where creating threads is not needed.
The PikeVM state is extended with a counter indicating when the prefix can be found next, and the PikeVM step can then call this external substring search function~\cite{prefix_verif}.

In our compiler, this string search is a runtime function with a contract.
We provide two verified implementations for it: a naive search and a chunk-based search~\cite{mula_simd_string_search} that is vectorizable by GCC.

\subsection{Result: Correctness of the Clight matcher}

The resulting matcher specification requires the following premises:
\begin{itemize}
  \item Properties satisfiable in Rocq---runtime functions satisfy the contracts required by our Clight compiler, a configured seen set is correct, the global environment is well formed
  \item Runtime properties---the input regex $\var{r}$ is supported, the optional seen-set entry requirement is satisfied (for the generation-based seen set it is $|\var{s}|<\mC{MAX_INT}$, where $\var{s}$ is the input)
\end{itemize}
If these properties are satisfied, the matcher's correctness theorem certifies that:
\begin{theorem}[Correctness certificate of the Clight matcher]
\begin{align*}
& \exists!\, \var{v}.\; \{\, \langle\semname{mk\_matcher}\, \var{pikevm}_{\IR}\rangle(\var[\sym{ptr}]{code},\, \var[\sym{ptr}]{s}) \;|\; \var[\sym{ptr}]{code} \mapsto \langle\semname{compile}_{\sym{Linden}}\, \var{r}\rangle \,\ast\, \var[\sym{ptr}]{s} \mapsto \langle\var{s}\rangle \,\ast\, \var{R}\,\} \;\clightsteps\; \\
& \quad \{\, \mC{return}\, \var{v}
  \;|\; \var{v} \mapsto \langle\semname{pikevm}\, (\semname{compile}_{\sym{Linden}}\, \var{r})\, \var{s}\rangle \,\ast\, \var[\sym{ptr}]{code} \mapsto \langle\semname{compile}_{\sym{Linden}}\, \var{r}\rangle \,\ast\, \var[\sym{ptr}]{s} \mapsto \langle\var{s}\rangle \,\ast\, \var{R}\,\}
\end{align*}
\end{theorem}

%% file: chapters/case_studies.tex
We use case studies and benchmarks to explore the following questions: can our matcher integrate into larger, unverified software (integration)? Can our relational-compilation pipeline accommodate extensions and adapt to upstream changes (extensibility)? Does our implementation exhibit the expected asymptotics on known ReDoS cases (scaling)? And how does our matcher's performance compare to a state-of-the-art implementation of the PikeVM?

\subsection{Integration: Replacing a JavaScript engine's regex matcher}\label{sec:integration}

We integrate our verified matcher within the V8 host JavaScript engine, used by Chromium-based browsers and by Node.js.
V8 has two regex matchers: an unverified backtracker (with a native compiler), and an unverified implementation of the PikeVM~\cite{non_backtrack_v8} (selected by the \C{/l} regex flag).
V8's PikeVM has a feature set very similar to ours, except that it does not use prefix acceleration (so we turn it off on our side in benchmarks) nor the \C{/d} flag, but it does support lookarounds.  Neither of us supports the case-insensitivity and Unicode flags (\C{/i} and \C{/u}).

Integrating our matcher next to \C{/l}'s PikeVM under a new \C{/L} flag is straightforward, requiring about 500 lines of code, \textasciitilde300 of which are routine.
V8's bytecode is close but not identical to ours, so we fork \C{/l}'s compiler, modifying it to produce our own format and our own representation of character descriptors (\textasciitilde130 lines).
V8 has many representations for strings, but flattens them down to just two when matching a regex: 8-bit Latin-1 sequences and 16-bit UTF-16 code unit sequences.  Accordingly, we generate two variants of our engine (720 lines each) with different template choices for character functions, and pick at runtime: this lets us work with native V8 strings without copies.
We use verified Clight implementations for all other templated components (860 lines), but we swap out \C{malloc} and \C{free} to approximate \C{/l}'s memory allocation strategy more closely.
Integration is greatly facilitated by the fact that our bytecode and auxiliary data structures are position-independent (they do not contain pointers): as a result, they do not require pointer fixups when V8's moving garbage collector relocates our bytecode and data.

The resulting regex engine (Chromium's frontend plus our matcher) performs well: it passes Chromium's relevant tests and it performs consistently faster (by an average of about 20\%) than Chromium's PikeVM on V8's own RegExp benchmarks.  Profiling suggests that the difference is mostly due to a more lightweight handling of threads (V8 \C{/l}'s thread lists copy threads by value whereas we store pointers).

\subsection{Extensibility: new instructions and encodings}
\label{sec:branch}

Deriving verified \ir{} code from Gallina lets us easily adapt to upstream changes and explore representation changes.  We illustrate this by adapting to a recent addition in Linden's PikeVM model (predicated forks) and by optimizing the layout of fork instructions.

When an analysis can predict that the two targets of a \rocq{Fork @\var[1]{\ell}@ @\var[2]{\ell}@} start by consuming different characters, then Linden annotates the instruction with a character descriptor \rocq{cd} that describes characters that \var[2]{\ell} cannot match.
For instance, the disjunction in \texttt{(a|b?)c} is unambiguous: matching \rocq{a} is mandatory on the left side, while the right side must begin with \rocq{b} or \rocq{c}.
So, Linden generates a \rocq{Fork} annotated with \texttt{[a]}.
Linden's PikeVM model then checks these annotations to spawn just one instead of two threads when encountering a predicated fork.

Adjusting to this new annotation is straightforward: instead of changing all forks, we augment the representation predicate of the bytecode to add a separate \rocq{Branch} instruction for predicated forks, and add lemmas to read its fields.  We then add an additional case to the relational-compilation lemma that handles matches on the bytecode.  No new PIR instructions are needed.  On a standard benchmark (below), adding branches enables a 25-30\% average speedup on the 13 affected inputs (of 41), with alternation-heavy examples getting up to 2x faster; unaffected inputs see no performance changes (the bytecode is unchanged).

We perform a separate space optimization by leveraging a Linden compilation invariant: a fork instruction is always followed by the code of one of its targets, so each fork has one label equal to the fork's address plus 1.  Carrying this invariant through the relational compilation process lets us replace uses of that label in branch instructions with the expression \rocq{@\var{pc}@ + 1} during relational compilation and use a more compact encoding that stores just the other label. This space optimization has no performance impact on regexes whose bytecode fits in cache.

\subsection{Scaling and performance}
Linden proves that the PikeVM takes a number of steps linear in the length of the input string.  Yet, if naively run using Rocq's unverified extraction to OCaml, its PikeVM model is not just slow (two orders of magnitude slower than our matcher): in some cases, its data structures perform a linear amount of work per step, yielding quadratic behavior. Our matcher's data structures perform operations per step at most linear in the size of the regex, and so we observe (without proof) the expected complexity (\autoref{fig:scaling}).

Our matcher also performs well in absolute terms.  While the PikeVM is just a small part of a mature regex engine, it is still the subject of careful optimization.  We use the js/rust part of the \texttt{rebar} counting suite~\cite{rebar}, excluding \C{/i} and \C{/u}, to perform two comparisons.

First, we benchmark ourselves against the only other verified PikeVM that we are aware of, Lean-Regex.  We find that we are about 7 times faster (5 to 15x) than it without prefix acceleration, more (4 to 800x) with it (Lean-Regex checks single characters sequentially, while we perform a vectorizable search for a full prefix).  Second, using the \rust crate as a reference, we evaluate the following configurations: V8's original \C{/l} mode; our own integration in V8; the same with branch instructions and prefix acceleration; and a standalone version of our matcher (disconnected from V8), itself with and without branches and prefix acceleration.

To produce a standalone engine around our matcher, we extract Linden's verified bytecode compiler to OCaml, then compile this OCaml code to JavaScript with Melange, and link it with \texttt{regexpp}, a regex-parsing library.
Thin adapters let us ingest \texttt{regexpp}'s ASTs and output a binary image of the bytecode and supporting data needed by the C version of our matcher.
At run time, a small C wrapper loads this image (since it is position-independent, it needs no relocations) and runs this matcher.
We use the same instantiations of templated components as for V8, along with a tiny custom recycling memory allocator (\textasciitilde20 lines of C code).

\begin{wrapfigure}{r}{0.5\textwidth}
  \includegraphics[width=0.5\textwidth]{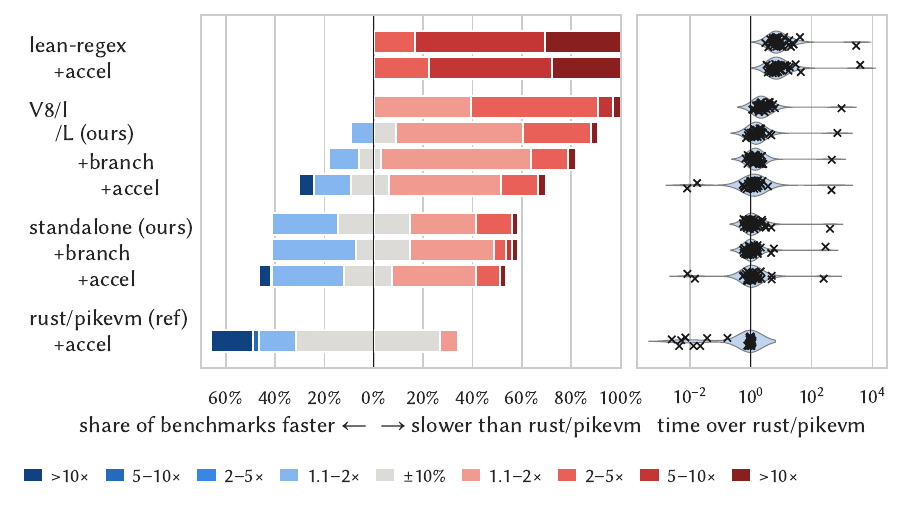}
  \caption{Our PikeVM implementation performs competitively with a state-of-the-art implementation, edging out \rust's PikeVM in a quarter to half of benchmarks depending on configuration (axes truncated asymmetrically for space)}
  \label{fig:performance}
\end{wrapfigure}

Detailed results are given in \autoref{sec:performance-details}; \autoref{fig:performance} instead summarizes the impact of various configurations relative to the \rust baseline.  Overall, we find that we perform similarly to \rust: comparing with and without prefix acceleration on both sides, we are faster on about a third of \texttt{rebar} inputs without prefix acceleration and a quarter with it, and slower on others. \rust has the edge in three cases: multi-prefix acceleration (it supports accelerating sets of prefixes while we support just one), compilation of bounded repetitions (Linden's compiler produces suboptimal code), and special-casing unions of constant strings (\rust builds a trie and walks it).

%% file: chapters/discussion.tex
\myparagraph{Trusted computing base}
The resulting C regex matcher's trusted computing base (TCB) includes the Rocq prover's kernel and the faithfulness of the specifications at both ends: Warblre for ECMAScript regexes and Clight as a subset of C\footnote{This also includes the correctness of CompCert's memory model and external function specifications.}. When using external implementations for runtime functions, we also assume their correctness---for V8 integration this includes the allocator. Finally, we depend on the correctness of CompCert's Clight-to-C printer and any downstream compilers, linkers and assemblers used to run the code.
We use no axioms beyond the ones CompCert and Linden assume.

% The trusted computing base is
% \begin{itemize}
%   \item On the algorithm side: Warblre + (additional checks for Linden's PikeVM?)
%   \item Rocq's kernel
%   \item Target language semantics (C or assembly)
%   \item Assumed external implementations of runtime functions, whose satisfaction of the runtime contracts remains an assumption
%   \item Extraction, if we're compiling with CompCert (otherwise, the C compiler)
%   \item parts of libc (at least the allocators)
%   \item depending on how we run it, the linker
%   \item if we're not compiling with CompCert, the CompCert Clight printer
% \end{itemize}

% Steps to check the proofs: dune build -> extraction -> compilation -> linking -> execution + rocqchk

\myparagraph{Generality}
One direction for future work is to explore extending the compilation pipeline from our intermediate language to other targets, such as Wasm.
The same pipeline could potentially be reused to compile other string-processing algorithms, from memoized backtracking matchers (which can use the same bytecode) to specialized matchers and, potentially, more distant algorithms such as PEG parsers.
Finally, the compilation framework could also be used on a PikeVM specialized to a regex known at compile time. In a small case study, we relationally compiled a manually written PikeVM specialized to a tiny regex, which only required one trivial change.

\myparagraph{Automation}
The current compilation pipeline requires manual reshaping. These steps could be supported interactively or even automated. Half of this reshaping could be automated with a certifying deforestation procedure (or set of tactics) for Gallina programs.
Similarly, for regexes known at compile time, it would be valuable to have a certifying meta-program that specializes the PikeVM automatically or interactively. This would require good heuristics for partial evaluation during specialization.
Additionally, Linden's PikeVM correctness proof uses an equivalent small-step relational definition of the algorithm rather than the functional program directly. This raises the question of whether relational compilation could start directly from that definition. Alternatively, a proof-producing transformation could derive the functional implementation.

\myparagraph{Complexity guarantees}
We prove the functional correctness of the final Clight matcher. However, one motivation for verifying PikeVM is its worst-case linearity in the input length. Future work could establish complexity guarantees for the derived implementation as well.

%% file: chapters/related_work.tex
\subsection{Verified compilation for verified software}

\myparagraph{Verified compilation from an ITP}
We use relational compilation~\cite{IJCAR20,Rupicola} for compiling shallowly embedded programs in a proof-producing way. Similarly to us, Rupicola~\cite{Rupicola} is also meant for compiling EDSLs to low-level code, but tries to cross a bigger gap by compiling immediately to Bedrock2~\cite{Gruetter_2025,erbsenIntegrationVerificationSoftware2021}. We use an IR to make our relational compilation scale better.
Proof-producing translation~\cite{MYREEN_OWENS_2014,abrahamssonProofProducingSynthesisCakeML2020} uses a similar technique to produce correct CakeML~\cite{cakeml,cakeml_back} code from HOL4~\cite{slindBriefOverviewHOL42008}, which is general-purpose and doesn't allow for our flexibility of representation.
Other similar approaches depend on using a mixed embedding---writing and proving programs with special deeply embedded constructs that are often used for low-level operations. Imperative HOL~\cite{imperative_hol,imperative_hol_to_llvm,lammichRefinementImperativeHOL2019} extends Isabelle/HOL~\cite{isabelle_hol} with a heap monad and a proof-producing way to translate some Isabelle/HOL programs. KaRaMeL~\cite{karamel} introduces a subset of F*~\cite{fstar} with imperative features called Low* that can be compiled to C in an unverified way. In Rocq~\cite{rocq} a very similar approach is used by GallinaC~\cite{gallinac} which introduces low-level features like loops as deeply embedded constructs. We differ from these approaches by offering more flexibility in the lowering choices.

\myparagraph{Verified low-level code}
There exist several verified compilers that generate low-level code by targeting Clight, like us: CertiRocq~\cite{anandCertiCoqVerifiedCompiler}, Capla~\cite{capla}, Velus~\cite{velus}. None of them allow for the type of modularity that we do for datatype representations.
Frameworks based on separation logic like Iris~\cite{Iris}, RefinedC~\cite{RefinedC}, VST~\cite{VST}, and CFML~\cite{CFML} provide a way to write and verify a program directly in a low-level language. Our approach decouples the logical proof of correctness from the proof of lowering, which improves maintainability.
A slightly different approach for verification of low-level code is a compiler that generates both a deeply embedded model of a program and a shallowly embedded one, together with a correspondence proof between the two. This way, one can prove program properties on the generated shallowly-embedded program; this is an approach introduced by Cogent~\cite{cogent}, and recently shared by Barocq~\cite{barocq}.

\subsection{Verification of regex matching}

% this paragraph can go if needed
\myparagraph{Semantics of realistic regexes}
Our final theorems are stated against the Warblre~\cite{Warblre} mechanization of ECMAScript regexes.
Other formalizations of ECMAScript regexes have been designed in many forms~\cite{regex_repair,regex_repair2,expose,psst,perry_derivatives}, but only Warblre is a faithful line-by-line translation.

Other aspects of modern regex semantics have also been partly mechanized, like the disambiguation policy of POSIX~\cite{posix_lexing,perry_derivatives}, or the span semantics underlying the RE\# engine~\cite{extended_resharp}.
We believe that the compilation pipeline presented in this paper could straightforwardly be used for other regex languages, once provided with a verified PikeVM algorithm: only the capture group reset instructions are designed specifically for ECMAScript.

\myparagraph{Lean-Regex}
The verified regex engine closest to ours is Lean-Regex~\cite{lean_regex}, which also executes a formally verified PikeVM, inspired by the \rust engine. % say something about Lean-Regex efficient data-structures?
Lean-Regex also includes a verified backtracker.
Our work exhibits a stronger theorem in several aspects.
First, our correctness theorem is phrased with regard to the mechanization of an existing real-world regex semantics.
Second, our theorem fully characterizes the result of the PikeVM: while the code in Lean-Regex handles priority, its specification does not characterize that the returned match is the top-priority match expected by backtracking semantics.
Third, our compilation to C is entirely formally verified, while the Lean-Regex execution depends on the correctness of the unverified Lean compiler.

\myparagraph{Verified regex matchers}
Other formally verified regex matchers are designed for standard regular expressions with simpler specifications, which describe languages rather than string-segmenting programs. They sometimes include extensions like intersection or complement, or the \textit{maximal-munch} property in lexers, but none of them support backtracking semantics. None support capture groups, but some do support a form of submatch information by returning \textit{parse trees}~\cite{certified_bitcoded,posix_verified}.

Verified lexers and lexer generators include a formally verified regex engine; this includes Verbatim~\cite{verbatim}, Verbatim++~\cite{verbatim_pp}, Coqlex~\cite{coqlex}, or ZipLex~\cite{ziplex}.
Importantly, Verbatim, Verbatim++ and Coqlex are all written and verified in Rocq, then use the unverified Rocq extraction to produce executable code, while our pipeline provides guarantees about the compiled C code. ZipLex does not require extraction, but trusts the Stainless model of the Scala semantics, for which there is no verified compiler.
Other regex-based lexers have also been verified in Isabelle/HOL~\cite{nipkow_lexical,posix_verified}, but focus on a high-level model.
The \textit{parsing} problem has been verified in Agda~\cite{certified_bitcoded}, and the code can then be compiled to Haskell, but without any formal guarantees.
Rather than a full engine, regexes have also been translated to verified native code, by reusing the CakeML pipeline~\cite{verified_components}.

\myparagraph{Verified linear algorithms for more regex features}
Recent work has also formally verified linear-time algorithms for features that are currently not supported by our engine.
For instance, linear algorithms for lookarounds have been verified in~\cite{verified_lookarounds,lean_lookarounds}.
However, these algorithms are not directly applicable to our JavaScript setting, as they do not follow backtracking semantics, and do not support capture groups.
There exist linear-time algorithms specifically for JavaScript lookarounds with groups~\cite{regelk}, presented as extensions of the PikeVM.
As future work, should these algorithms be added to and verified in Linden, we could adapt our pipeline to support their compilation.
% this can be cut
These algorithms require compiling lookaround subexpressions to separate bytecode NFAs, and running the PikeVM backward (building a table of input positions where lookarounds hold).
To support them, we expect that extending \ir{} with multiple bytecode units, instructions to read and write this table, as well as to explore the input string in both directions, should be sufficient.

% I wrote that, but it does not belong in the verified section
%% Outside of lookarounds, recent work has focused on matching counted quantifiers independently of the quantifier bounds~\cite{countingsetautomata,synchro_counting,bitvector}. Again, these algorithms are not directly applicable to the ECMAScript semantics.

%% file: bibliography.tex
%%% -*-BibTeX-*-
%%% Do NOT edit. File created by BibTeX with style
%%% ACM-Reference-Format-Journals [18-Jan-2012].

%% file: chapters/appendix.tex
\section{Manual deforestation of the PikeVM}\label{sec:deforestation}
The original code of the PikeVM algorithm was written with verification effort in mind, so concretely it uses this pattern:%
\begin{minted}{coq}
match (epsilon_step rer t s inp): epsilon_result with
| EpsActive nextactive => ...
| EpsMatch => ...
| EpsBlocked newt => ...
end
\end{minted}
Here, \rocq{epsilon_result} is constructed by the \semname{epsilon\_step} function, just to be immediately destructed in the match statement. We perform a manual case-of-case deforestation to get rid of this intermediate data structure.

\section{Compilation lemma for stack \texttt{match}}\label{sec:stack-match-compilation-lemma}
\begin{lemma}[Compiling a stack \rocq{match}]
\[
\dfrac{
  \begin{gathered}
  \irlookup[stack]{\var{st}}{\var{sr}} = \irconst{Some}(\operatorname{tail}(\var{stk})) \qquad
  \irlookup[thread]{\var{st}}{\var{tr}} = \operatorname{head}(\var{stk}) \\
  (\var{stk} = []) \;\implies\;
  \irassert{\irupdate[bool]{\var{st}}{\var{br}}{\irconst{false}}}\;
  \irrun{p_{\IR,\sym{empty}}}{k}{k}\;
  \irassert{\var{R}\;f_{\sym{empty}}} \\
  \forall\,\var{t},\var{ts}.\; (\var{stk} = \var{t} :: \var{ts}) \;\implies\;
  \irassert{\irupdate[thread]{\irupdate[bool]{\var{st}}{\var{br}}{\irconst{true}}}{\var{tr}_1}{\var{t}}}\;
  \irrun{p_{\IR,\sym{cons}}}{k}{k}\;
  \irassert{\var{R}\;(f_{\sym{cons}}\;\var{t}\;\var{ts})}
  \end{gathered}
}{
  \begin{gathered}
  \irassert{\var{st}}\;
  \irrun{\begin{aligned}
    &\ircode{Seq}\;(\ircode{Instr}\;(\ircode{non\_empty}\;\var{tr}\;\var{br})) \\[-0.5ex]
    &\;(\ircode{If}\;\var{br} \\[-0.5ex]
    &\quad (\ircode{Seq}\;(\ircode{Instr}\;(\ircode{copy\_thread}\;\var{tr}\;\var{tr}_1))\;p_{\IR,\sym{cons}}) \\[-0.5ex]
    &\quad\; p_{\IR,\sym{empty}})
  \end{aligned}}{k}{k}\;
  \irassert{\begin{aligned}
    &\var{R}\;(\text{\mintinline{coq}!match!}\;\var{stk}\;\text{\mintinline{coq}!with!} \\
    &\quad\text{\mintinline{coq}!| [] =>!}\;f_{\sym{empty}} \\
    &\quad\text{\mintinline{coq}!|!}\;t :: \var{ts}\;\text{\mintinline{coq}!=>!}\;f_{\sym{cons}}\;t\;\var{ts}\;\text{\mintinline{coq}!end!})
  \end{aligned}}
  \end{gathered}
}
\]
\end{lemma}
This lemma states that we can compile a \rocq{match} on a stack $\var{stk}$ (list of threads) if:
\begin{enumerate}
  \item the tail of $\var{stk}$ is in some stack register $\var{sr}$, the head is in some thread register $\var{tr}$, and
  \item we can compile both branches ($f_{\sym{empty}}$, $f_{\sym{cons}}$) to statements $p_{\IR,\sym{empty}}$ and $p_{\IR,\sym{cons}}$ in the correctly updated states
\end{enumerate}
Then the generated code is a call to the $\ircode{non\_empty}$ instruction that will assign its result to boolean register $\var{br}$, followed by an if on the value of $\var{br}$. The cons branch is preceded by a call to the $\ircode{copy\_thread}$ instruction.

\section{Specialized control-flow compilation}

Our IR has a switch command that dispatches the execution, based on the value of a pc register (\rocq{nat}), which takes a list of commands and chooses the one with the index equal to the pc. There is an issue with relationally compiling to this switch---just writing one compilation lemma that compiles a match on a nat will have two cases (\rocq{O} and \rocq{S}). And so, a match with 3 possible branches will be translated into two nested switches, which defeats the purpose of having a switch in the first place. In an ideal world, it would be possible to write a compilation lemma that contains an arbitrary number of consecutive branches. That, however, isn't possible without a meta-program. In order to be able to relationally compile such matches, we decouple matching the Gallina syntax from relationally compiling. Concretely, we write a meta-program that converts a \rocq{match} expression on consecutive numbers into a call of the \rocq{nth} function with the list constructed from the branches of the match:

\begin{minipage}[t]{0.36\textwidth}
  \centering
  \begin{minted}{coq}
match pc with
| 0 => branch0
| 1 => branch1
| _ => branch_else
end
  \end{minted}
\end{minipage}\hfill
\begin{minipage}[t]{0.06\textwidth}
$\rightarrow$
\end{minipage}\hfill
\begin{minipage}[t]{0.52\textwidth}
  \centering
  \begin{minted}{coq}
nth pc [branch0; branch1] branch_else
  \end{minted}
\end{minipage}

After this transformation, the branches are represented by a list, meaning that they can be quantified over and iterated over using standard Gallina syntax. This makes it possible to write a single compilation lemma that is able to generate a switch for a \rocq{match} expression on a pc value.
\begin{lemma}[Compiling a \var{pc} match on a list of branches]
\[
\dfrac{
  \begin{gathered}
  \irlookup[thread]{\var{st}}{\ircode{CURR}} = \var{t} \qquad
  \var{t}.\semname{pc} = \var{pc} \qquad
  \irlength(\var{branches}) = \irlength(\var{ir\_branches}) \\
  (\forall\,\var{n},\var{branch},p_{\IR}.\;
  \semname{nth\_error}\;\var{branches}\;\var{n} = \var{branch} \;\land
  \semname{nth\_error}\;\var{ir\_branches}\;\var{n} = p_{\IR} \;\land\; \\
  \var{pc} = \var{n} \implies \irassert{\irupdate[label]{\var{st}}{\var{lr}}{\var{pc}}}\;
  \irrun{p_{\IR}}{k}{k}\;\irassert{\var{R}\;\var{branch}}) \\
  (\irlength(\var{branches}) \le \var{pc} \implies
  \irassert{\irupdate[label]{\var{st}}{\var{lr}}{\var{pc}}}\;
  \irrun{p_{\IR,\var{otherwise}}}{k}{k}\;\irassert{\var{R}\;\var{otherwise}})
  \end{gathered}
}{
  \begin{gathered}
  \irassert{\var{st}}\;
  \irrun{\begin{aligned}
    &\ircode{Seq}\;(\ircode{Instr}\;(\ircode{get\_pc}\;\ircode{CURR}\;\var{lr})) \\[-0.5ex]
    &\quad (\ircode{SwitchPC}\;\var{lr}\;\var{ir\_branches}\;p_{\IR,\var{otherwise}})
  \end{aligned}}{k}{k}\;
  \irassert{\var{R}\;(\semname{nth}\;\var{pc}\;\var{branches}\;\var{otherwise})}
  \end{gathered}
}
\]
\end{lemma}
The lemma compiles a source expression \rocq{nth @\var{pc}@ @\var{branches}@ @\var{otherwise}@} to an IR \ircode{SwitchPC} on the current thread’s program counter, if every Gallina branch can be compiled and the default case can be compiled.

\section{Switch compilation details}

Both \ir{} and Clight use continuations to describe what remains to execute. This shared structure makes it natural to relate their continuations in the simulation proof. Switches present an exception: an \ir{} \rocq{break} exits a loop but not a switch, whereas a Clight \C{break} exits either. We designed \ir{} this way to make the relational compilation of loops possible. Placing compiled branches directly inside a Clight switch would therefore change the meaning of a break in a branch. A different approach is to instead just generate a set of nested \C{if}s---this would work perfectly with the compiler invariant, but wouldn't be efficient.

We instead use the switch only for dispatch: each case jumps to a label outside the switch. This retains the opportunity for jump-table compilation, but leaves a second problem: placing all labelled branches in a flat sequence loses the structure that the continuation relation expects. We combine the two approaches by placing the labelled branches inside a nested conditional. The switch selects a label; the conditional supplies the surrounding structure for the proof.
\begin{minipage}[t]{0.47\textwidth}
  \textbf{Unstructured arms}
  \begin{minted}[fontsize=\footnotesize]{C}
switch (x) {
  case 0: goto L0;
  ...
}
L0: COMPILE(arm0);
goto Lend;
...
Lend: ...
  \end{minted}
\end{minipage}\hfill
\begin{minipage}[t]{0.47\textwidth}
  \textbf{Structured arms}
  \begin{minted}[fontsize=\footnotesize]{C}
switch (x) {
  case 0: goto L0;
  ...
}
if (1) {
L0: COMPILE(arm0);
} else ...
  \end{minted}
\end{minipage}

Thus, dispatch and proof structure coexist: the switch selects the branch, while the labelled conditional retains the continuation structure expected by the simulation invariant.

\section{Seen-set API}\label{sec:seen-set-api-presentation}
A PikeVM seen set records whether a pair of program counter and loop condition has been visited. Its operations test and insert pairs, or clear the whole set. Unlike runtime function contracts, the seen-set API specifies expressions and statements emitted inline by a selected seen-set implementation. Each implementation must prove these fragments correct against the logical set and its memory representation. The compiler then uses those proofs without depending on the chosen layout. For example, the following obligation specifies a test. In it, $\var{info}$ describes the set representation and its metadata, \var{R} is the disjoint frame, and $\var{sb}$, $\var{sc}$, and $\var{sm}$ provide the implementation guard, generated code, and memory representation, respectively:
\begin{minted}{coq}
seen_get_correct : forall {VMS : VMSeen} ge env le m seen_expr pc_expr loopbool_expr
  br sr tr (seen : seenpcs) info R pc lb,
  eval_expr ge env le m seen_expr info.(seen_data_ptr) ->
  typeof seen_expr = sc.(seen_ptr_type) ->
  eval_expr ge env le m pc_expr (Vint (Int.repr (Z.of_nat pc))) ->
  typeof pc_expr = inttype ->
  eval_expr ge env le m loopbool_expr (Vint (if loopBool_to_bool lb then Int.one else Int.zero)) ->
  typeof loopbool_expr = booltype ->
  pc < info.(seen_code_bound) ->
  sb.(seen_guard) (Some info.(seen_meta)) (Iget_seen br sr tr) ->
  m |= sm.(seen_repr_pred) seen info ** R ->
  eval_expr ge env le m (sc.(seen_get_expr) seen_expr pc_expr loopbool_expr)
    (Vint (if inseenpc seen pc lb then Int.one else Int.zero)) /\
  m |= sm.(seen_repr_pred) seen
    (set_seen_metadata info (sb.(seen_metadata_update) (Iget_seen br sr tr) info.(seen_meta))) ** R;
\end{minted}
The contract states that, given a memory representation of the logical seen set and a valid program counter, the generated expression returns whether the pair (pc, loop condition) is in that set. It preserves the represented set and the caller’s frame, while applying the implementation’s specified update to proof metadata. The seen-set API allows even a test to update metadata; in the generation-based implementation, only a reset changes it. The contracts for \rocq{set} and \rocq{clear} similarly relate the generated code to the corresponding logical update; the compiler proof uses these contracts when simulating seen-set instructions.

\clearpage
\section{Detailed performance results}\label{sec:performance-details}
\begin{figure}[h!]
  \includegraphics[width=\textwidth]{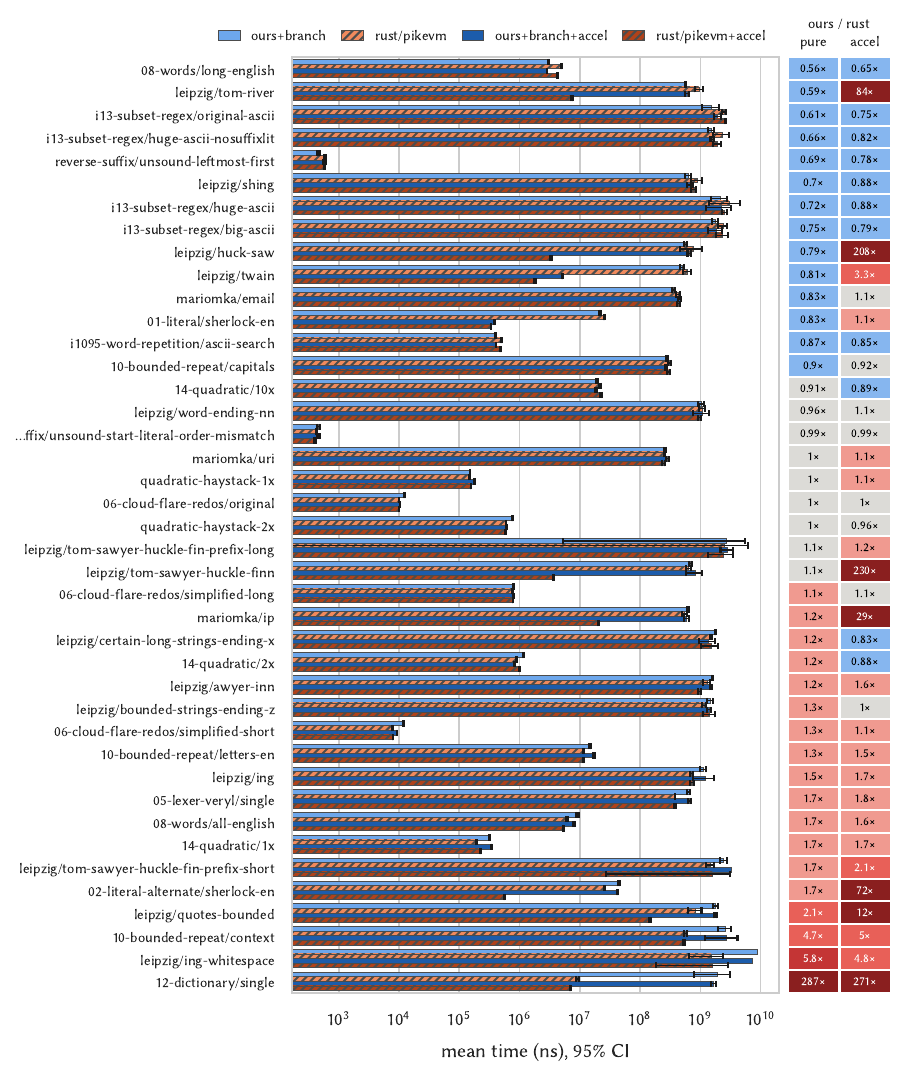}
  \caption{Detailed results on \texttt{rebar}, comparing \texttt{rust-regex} to our own PikeVM with and without prefix acceleration}
  \label{fig:performance-benchmarks}
\end{figure}
\clearpage
\begin{figure}[h!]
  \includegraphics[width=\textwidth]{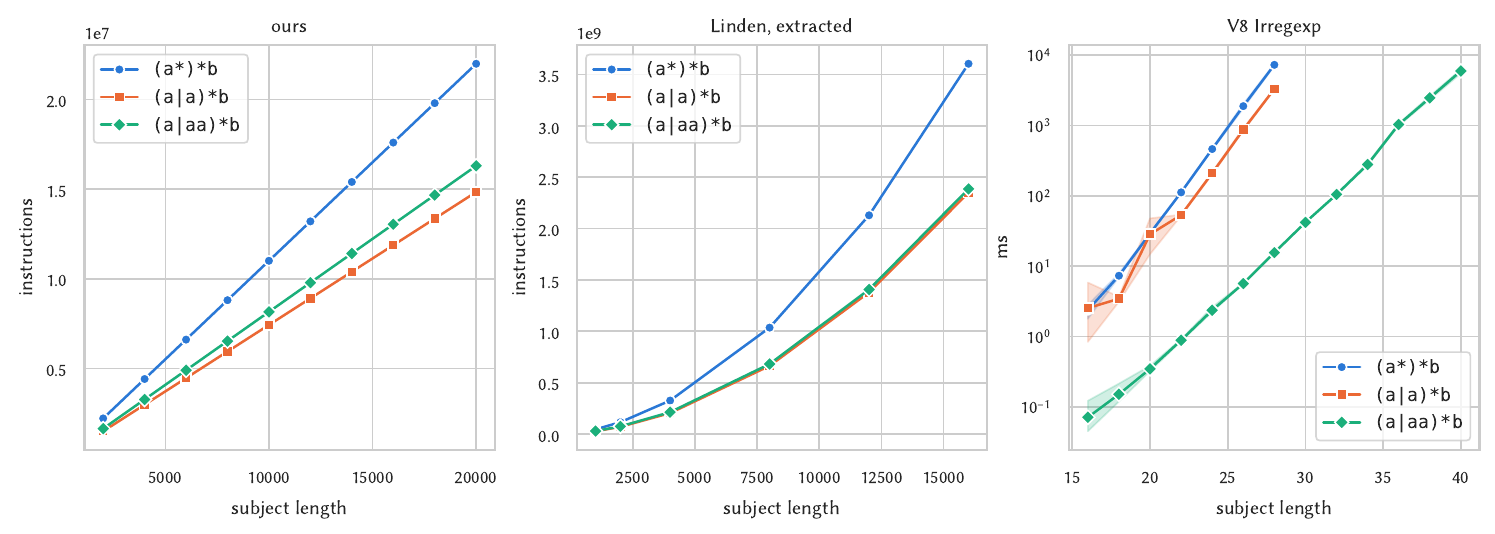}
  \caption{Scaling experiments on three very simple regexes.  In the string length, our matcher is linear; Linden extracted to OCaml is quadratic; and V8 Irregexp (the backtracking engine, not the PikeVM) is exponential. Note the logarithmic scale.}
  \label{fig:scaling}
\end{figure}

%% file: main.bbl
\begin{thebibliography}{79}

%%% ====================================================================
%%% NOTE TO THE USER: you can override these defaults by providing
%%% customized versions of any of these macros before the \bibliography
%%% command.  Each of them MUST provide its own final punctuation,
%%% except for \shownote{} and \showURL{}.  The latter does
%%% not use final punctuation, in order to avoid confusing it with
%%% the Web address.
%%%
%%% To suppress output of a particular field, define its macro to expand
%%% to an empty string, or better, \unskip, like this:
%%%
%%% \newcommand{\showURL}[1]{\unskip}   % LaTeX syntax
%%%
%%% \def \showURL #1{\unskip}           % plain TeX syntax
%%%
%%% ====================================================================

\ifx \showCODEN    \undefined \def \showCODEN     #1{\unskip}     \fi
\ifx \showISBNx    \undefined \def \showISBNx     #1{\unskip}     \fi
\ifx \showISBNxiii \undefined \def \showISBNxiii  #1{\unskip}     \fi
\ifx \showISSN     \undefined \def \showISSN      #1{\unskip}     \fi
\ifx \showLCCN     \undefined \def \showLCCN      #1{\unskip}     \fi
\ifx \shownote     \undefined \def \shownote      #1{#1}          \fi
\ifx \showarticletitle \undefined \def \showarticletitle #1{#1}   \fi
\ifx \showURL      \undefined \def \showURL       {\relax}        \fi
% The following commands are used for tagged output and should be
% invisible to TeX
\providecommand\bibfield[2]{#2}
\providecommand\bibinfo[2]{#2}
\providecommand\natexlab[1]{#1}
\providecommand\showeprint[2][]{arXiv:#2}
\makeatletter
\@ifundefined{NAT@parse@date}{}{\let\NAT@parse@date@orig\NAT@parse@date}
\@ifundefined{NAT@parse@date}{}{\def\NAT@parse@date#1#2#3#4#5#6@@{\NAT@parse@date@orig#1#2#3#4#5#6@@\def\NAT@tempyear{0000}\def\NAT@tempexlab{{?}}\ifx\NAT@year\NAT@tempyear\ifx\NAT@exlab\NAT@tempexlab\def\NAT@date{[n.\,d.]}\else\edef\NAT@date{[n.\,d.]\NAT@exlab}\fi\fi}}
\makeatother

\bibitem[Abrahamsson et~al\mbox{.}(2020)]%
        {abrahamssonProofProducingSynthesisCakeML2020}
\bibfield{author}{\bibinfo{person}{Oskar Abrahamsson}, \bibinfo{person}{Son
  Ho}, \bibinfo{person}{Hrutvik Kanabar}, \bibinfo{person}{Ramana Kumar},
  \bibinfo{person}{Magnus~O. Myreen}, \bibinfo{person}{Michael Norrish}, {and}
  \bibinfo{person}{Yong~Kiam Tan}.} \bibinfo{year}{2020}\natexlab{}.
\newblock \showarticletitle{Proof-{{Producing Synthesis}} of {{CakeML}} from
  {{Monadic HOL Functions}}}.
\newblock \bibinfo{journal}{\emph{Journal of Automated Reasoning}}
  \bibinfo{volume}{64}, \bibinfo{number}{7} (\bibinfo{date}{Oct.}
  \bibinfo{year}{2020}), \bibinfo{pages}{1287--1306}.
\newblock
\showISSN{1573-0670}
\href{https://doi.org/10.1007/s10817-020-09559-8}{doi:\nolinkurl{10.1007/s10817-020-09559-8}}


\bibitem[Aho(1991)]%
        {algopatternsstrings_aho}
\bibfield{author}{\bibinfo{person}{Alfred~V. Aho}.}
  \bibinfo{year}{1991}\natexlab{}.
\newblock \bibinfo{booktitle}{\emph{Algorithms for finding patterns in
  strings}}.
\newblock \bibinfo{publisher}{MIT Press}, \bibinfo{address}{Cambridge, MA,
  USA}, \bibinfo{pages}{255–300}.
\newblock
\showISBNx{0444880712}


\bibitem[Anand et~al\mbox{.}(2017)]%
        {anandCertiCoqVerifiedCompiler}
\bibfield{author}{\bibinfo{person}{Abhishek Anand}, \bibinfo{person}{Andrew
  Appel}, \bibinfo{person}{Greg Morrisett}, \bibinfo{person}{Zoe
  Paraskevopoulou}, \bibinfo{person}{Randy Pollack},
  \bibinfo{person}{Olivier~Savary Belanger}, \bibinfo{person}{Matthieu Sozeau},
  {and} \bibinfo{person}{Matthew Weaver}.} \bibinfo{year}{2017}\natexlab{}.
\newblock \showarticletitle{CertiCoq: A verified compiler for Coq}. In
  \bibinfo{booktitle}{\emph{The third international workshop on Coq for
  programming languages (CoqPL)}}.
\newblock


\bibitem[Appel(2011)]%
        {VST}
\bibfield{author}{\bibinfo{person}{Andrew~W. Appel}.}
  \bibinfo{year}{2011}\natexlab{}.
\newblock \showarticletitle{Verified software toolchain}. In
  \bibinfo{booktitle}{\emph{Proceedings of the 20th European Conference on
  Programming Languages and Systems: Part of the Joint European Conferences on
  Theory and Practice of Software}} (Saarbr{\"u}cken, Germany)
  \emph{(\bibinfo{series}{ESOP'11/ETAPS'11})}.
  \bibinfo{publisher}{Springer-Verlag}, \bibinfo{address}{Berlin, Heidelberg},
  \bibinfo{pages}{1–17}.
\newblock
\showISBNx{9783642197178}


\bibitem[Barri{\`e}re et~al\mbox{.}(2026)]%
        {Linden}
\bibfield{author}{\bibinfo{person}{Aur{\`e}le Barri{\`e}re},
  \bibinfo{person}{Victor Deng}, {and} \bibinfo{person}{Cl{\'e}ment
  Pit-Claudel}.} \bibinfo{year}{2026}\natexlab{}.
\newblock \showarticletitle{Formal Verification for JavaScript Regular
  Expressions: A Proven Mechanized Semantics and Its Applications}.
\newblock \bibinfo{journal}{\emph{Proc. ACM Program. Lang.}}
  \bibinfo{volume}{10}, \bibinfo{number}{POPL}, Article \bibinfo{articleno}{68}
  (\bibinfo{date}{Jan.} \bibinfo{year}{2026}), \bibinfo{numpages}{30}~pages.
\newblock
\href{https://doi.org/10.1145/3776710}{doi:\nolinkurl{10.1145/3776710}}


\bibitem[Barri{\`{e}}re and Pit{-}Claudel(2024)]%
        {regelk}
\bibfield{author}{\bibinfo{person}{Aur{\`{e}}le Barri{\`{e}}re} {and}
  \bibinfo{person}{Cl{\'{e}}ment Pit{-}Claudel}.}
  \bibinfo{year}{2024}\natexlab{}.
\newblock \showarticletitle{Linear Matching of JavaScript Regular Expressions}.
\newblock \bibinfo{journal}{\emph{Proc. {ACM} Program. Lang.}}
  \bibinfo{volume}{8}, \bibinfo{number}{{PLDI}} (\bibinfo{year}{2024}),
  \bibinfo{pages}{1336--1360}.
\newblock
\href{https://doi.org/10.1145/3656431}{doi:\nolinkurl{10.1145/3656431}}


\bibitem[Berglund and {van der Merwe}(2023)]%
        {reexamine_backref}
\bibfield{author}{\bibinfo{person}{Martin Berglund} {and}
  \bibinfo{person}{Brink {van der Merwe}}.} \bibinfo{year}{2023}\natexlab{}.
\newblock \showarticletitle{Re-examining regular expressions with
  backreferences}.
\newblock \bibinfo{journal}{\emph{Theoretical Computer Science}}
  \bibinfo{volume}{940} (\bibinfo{year}{2023}), \bibinfo{pages}{66--80}.
\newblock
\showISSN{0304-3975}
\href{https://doi.org/10.1016/j.tcs.2022.10.041}{doi:\nolinkurl{10.1016/j.tcs.2022.10.041}}


\bibitem[Blazy(2024)]%
        {Blazy_2024}
\bibfield{author}{\bibinfo{person}{Sandrine Blazy}.}
  \bibinfo{year}{2024}\natexlab{}.
\newblock \showarticletitle{From Mechanized Semantics to Verified Compilation:
  the Clight Semantics of CompCert}. In \bibinfo{booktitle}{\emph{Fundamental
  Approaches to Software Engineering}}, \bibfield{editor}{\bibinfo{person}{Dirk
  Beyer} {and} \bibinfo{person}{Ana Cavalcanti}} (Eds.).
  \bibinfo{publisher}{Springer Nature Switzerland}, \bibinfo{address}{Cham},
  \bibinfo{pages}{1--21}.
\newblock
\showISBNx{978-3-031-57259-3}


\bibitem[Blazy and Leroy(2009)]%
        {Clight09}
\bibfield{author}{\bibinfo{person}{Sandrine Blazy} {and}
  \bibinfo{person}{Xavier Leroy}.} \bibinfo{year}{2009}\natexlab{}.
\newblock \showarticletitle{Mechanized semantics for the {Clight} subset of the
  {C} language}.
\newblock \bibinfo{journal}{\emph{Journal of Automated Reasoning}}
  \bibinfo{volume}{43}, \bibinfo{number}{3} (\bibinfo{year}{2009}),
  \bibinfo{pages}{263--288}.
\newblock
\urldef\tempurl%
\url{http://xavierleroy.org/publi/Clight.pdf}
\showURL{%
\tempurl}


\bibitem[Bourke et~al\mbox{.}(2017)]%
        {velus}
\bibfield{author}{\bibinfo{person}{Timothy Bourke}, \bibinfo{person}{L{\'e}lio
  Brun}, \bibinfo{person}{Pierre-{\'E}variste Dagand}, \bibinfo{person}{Xavier
  Leroy}, \bibinfo{person}{Marc Pouzet}, {and} \bibinfo{person}{Lionel Rieg}.}
  \bibinfo{year}{2017}\natexlab{}.
\newblock \showarticletitle{A formally verified compiler for Lustre}.
\newblock \bibinfo{journal}{\emph{SIGPLAN Not.}} \bibinfo{volume}{52},
  \bibinfo{number}{6} (\bibinfo{date}{June} \bibinfo{year}{2017}),
  \bibinfo{pages}{586–601}.
\newblock
\showISSN{0362-1340}
\href{https://doi.org/10.1145/3140587.3062358}{doi:\nolinkurl{10.1145/3140587.3062358}}


\bibitem[Bulwahn et~al\mbox{.}(2008)]%
        {imperative_hol}
\bibfield{author}{\bibinfo{person}{Lukas Bulwahn}, \bibinfo{person}{Alexander
  Krauss}, \bibinfo{person}{Florian Haftmann}, \bibinfo{person}{Levent
  Erk{\"o}k}, {and} \bibinfo{person}{John Matthews}.}
  \bibinfo{year}{2008}\natexlab{}.
\newblock \showarticletitle{Imperative Functional Programming with
  Isabelle/HOL}. In \bibinfo{booktitle}{\emph{Proceedings of the 21st
  International Conference on Theorem Proving in Higher Order Logics}}
  (Montreal, P.Q., Canada) \emph{(\bibinfo{series}{TPHOLs '08})}.
  \bibinfo{publisher}{Springer-Verlag}, \bibinfo{address}{Berlin, Heidelberg},
  \bibinfo{pages}{134–149}.
\newblock
\showISBNx{9783540710653}
\href{https://doi.org/10.1007/978-3-540-71067-7_14}{doi:\nolinkurl{10.1007/978-3-540-71067-7_14}}


\bibitem[Chargu{\'e}raud(2011)]%
        {CFML}
\bibfield{author}{\bibinfo{person}{Arthur Chargu{\'e}raud}.}
  \bibinfo{year}{2011}\natexlab{}.
\newblock \showarticletitle{Characteristic formulae for the verification of
  imperative programs}. In \bibinfo{booktitle}{\emph{Proceedings of the 16th
  ACM SIGPLAN International Conference on Functional Programming}} (Tokyo,
  Japan) \emph{(\bibinfo{series}{ICFP '11})}. \bibinfo{publisher}{Association
  for Computing Machinery}, \bibinfo{address}{New York, NY, USA},
  \bibinfo{pages}{418–430}.
\newblock
\showISBNx{9781450308656}
\href{https://doi.org/10.1145/2034773.2034828}{doi:\nolinkurl{10.1145/2034773.2034828}}


\bibitem[Chassot and Kuncak(2026)]%
        {ziplex}
\bibfield{author}{\bibinfo{person}{Samuel Chassot} {and}
  \bibinfo{person}{Viktor Kuncak}.} \bibinfo{year}{2026}\natexlab{}.
\newblock \showarticletitle{Formally Verified Linear-Time Invertible Lexing}.
  In \bibinfo{booktitle}{\emph{Computer Aided Verification - 38th International
  Conference, {CAV} 2026, Lisbon, Portugal, July 26-29, 2026, Proceedings, Part
  {II}}} \emph{(\bibinfo{series}{Lecture Notes in Computer Science},
  Vol.~\bibinfo{volume}{16683})}, \bibfield{editor}{\bibinfo{person}{Eva
  Darulova}, \bibinfo{person}{Anthony~W. Lin}, {and} \bibinfo{person}{Philipp
  R{\"{u}}mmer}} (Eds.). \bibinfo{publisher}{Springer},
  \bibinfo{pages}{141--164}.
\newblock
\href{https://doi.org/10.1007/978-3-032-32526-6\_7}{doi:\nolinkurl{10.1007/978-3-032-32526-6\_7}}


\bibitem[Chattopadhyay et~al\mbox{.}(2025)]%
        {verified_lookarounds}
\bibfield{author}{\bibinfo{person}{Agnishom Chattopadhyay},
  \bibinfo{person}{Wu~Angela Li}, {and} \bibinfo{person}{Konstantinos
  Mamouras}.} \bibinfo{year}{2025}\natexlab{}.
\newblock \showarticletitle{Verified and Efficient Matching of Regular
  Expressions with Lookaround}. In \bibinfo{booktitle}{\emph{Proceedings of the
  14th {ACM} {SIGPLAN} International Conference on Certified Programs and
  Proofs, {CPP} 2025, Denver, CO, USA, January 20-21, 2025}},
  \bibfield{editor}{\bibinfo{person}{Kathrin Stark}, \bibinfo{person}{Amin
  Timany}, \bibinfo{person}{Sandrine Blazy}, {and} \bibinfo{person}{Nicolas
  Tabareau}} (Eds.). \bibinfo{publisher}{{ACM}}, \bibinfo{pages}{198--213}.
\newblock
\href{https://doi.org/10.1145/3703595.3705884}{doi:\nolinkurl{10.1145/3703595.3705884}}


\bibitem[Chavanon et~al\mbox{.}(2026)]%
        {barocq}
\bibfield{author}{\bibinfo{person}{Clément Chavanon}, \bibinfo{person}{Henrik
  Karlsson}, \bibinfo{person}{Frédéric Besson}, \bibinfo{person}{Sandrine
  Blazy}, {and} \bibinfo{person}{Roberto Guanciale}.}
  \bibinfo{year}{2026}\natexlab{}.
\newblock \showarticletitle{Towards Verifiable System Code using a DSL Compiled
  to Efficient and Readable C Code}. In \bibinfo{booktitle}{\emph{Proceedings
  of the 27th ACM SIGPLAN/SIGBED International Conference on Languages,
  Compilers, and Tools for Embedded Systems}} \emph{(\bibinfo{series}{LCTES
  ’26})}. \bibinfo{publisher}{Association for Computing Machinery},
  \bibinfo{address}{New York, NY, USA}, \bibinfo{pages}{85–96}.
\newblock
\showISBNx{979-8-4007-2721-4}
\href{https://doi.org/10.1145/3814943.3816170}{doi:\nolinkurl{10.1145/3814943.3816170}}


\bibitem[Chen et~al\mbox{.}(2022)]%
        {psst}
\bibfield{author}{\bibinfo{person}{Taolue Chen}, \bibinfo{person}{Alejandro
  Flores{-}Lamas}, \bibinfo{person}{Matthew Hague}, \bibinfo{person}{Zhilei
  Han}, \bibinfo{person}{Denghang Hu}, \bibinfo{person}{Shuanglong Kan},
  \bibinfo{person}{Anthony~W. Lin}, \bibinfo{person}{Philipp R{\"{u}}mmer},
  {and} \bibinfo{person}{Zhilin Wu}.} \bibinfo{year}{2022}\natexlab{}.
\newblock \showarticletitle{Solving string constraints with Regex-dependent
  functions through transducers with priorities and variables}.
\newblock \bibinfo{journal}{\emph{Proceedings of the {ACM} on Programming
  Languages}} \bibinfo{volume}{6}, \bibinfo{number}{{POPL}}
  (\bibinfo{year}{2022}), \bibinfo{pages}{1--31}.
\newblock
\href{https://doi.org/10.1145/3498707}{doi:\nolinkurl{10.1145/3498707}}


\bibitem[Chida and Terauchi(2023a)]%
        {lookahead_backref}
\bibfield{author}{\bibinfo{person}{Nariyoshi Chida} {and}
  \bibinfo{person}{Tachio Terauchi}.} \bibinfo{year}{2023}\natexlab{a}.
\newblock \showarticletitle{On Lookaheads in Regular Expressions with
  Backreferences}.
\newblock \bibinfo{journal}{\emph{{IEICE} Trans. Inf. Syst.}}
  \bibinfo{volume}{106}, \bibinfo{number}{5} (\bibinfo{year}{2023}),
  \bibinfo{pages}{959--975}.
\newblock
\href{https://doi.org/10.1587/TRANSINF.2022EDP7098}{doi:\nolinkurl{10.1587/TRANSINF.2022EDP7098}}


\bibitem[Chida and Terauchi(2023b)]%
        {regex_repair}
\bibfield{author}{\bibinfo{person}{Nariyoshi Chida} {and}
  \bibinfo{person}{Tachio Terauchi}.} \bibinfo{year}{2023}\natexlab{b}.
\newblock \showarticletitle{Repairing Regular Expressions for Extraction}.
\newblock \bibinfo{journal}{\emph{Proceedings of the {ACM} on Programming
  Languages}} \bibinfo{volume}{7}, \bibinfo{number}{{PLDI}}
  (\bibinfo{year}{2023}), \bibinfo{pages}{1633--1656}.
\newblock
\href{https://doi.org/10.1145/3591287}{doi:\nolinkurl{10.1145/3591287}}


\bibitem[Chida and Terauchi(2024)]%
        {regex_repair2}
\bibfield{author}{\bibinfo{person}{Nariyoshi Chida} {and}
  \bibinfo{person}{Tachio Terauchi}.} \bibinfo{year}{2024}\natexlab{}.
\newblock \showarticletitle{Repairing Regex-Dependent String Functions}. In
  \bibinfo{booktitle}{\emph{Proceedings of the 39th {IEEE/ACM} International
  Conference on Automated Software Engineering, {ASE} 2024, Sacramento, CA,
  USA, October 27 - November 1, 2024}},
  \bibfield{editor}{\bibinfo{person}{Vladimir Filkov},
  \bibinfo{person}{Baishakhi Ray}, {and} \bibinfo{person}{Minghui Zhou}}
  (Eds.). \bibinfo{publisher}{{ACM}}, \bibinfo{pages}{294--305}.
\newblock
\href{https://doi.org/10.1145/3691620.3695005}{doi:\nolinkurl{10.1145/3691620.3695005}}


\bibitem[Cox(2009)]%
        {regexp_vm_approach}
\bibfield{author}{\bibinfo{person}{Russ Cox}.} \bibinfo{year}{2009}\natexlab{}.
\newblock \bibinfo{title}{Regular Expression Matching: the Virtual Machine
  Approach}.
\newblock
  \bibinfo{howpublished}{\url{https://swtch.com/~rsc/regexp/regexp2.html}}.
\newblock


\bibitem[Davis et~al\mbox{.}(2018)]%
        {redos_impact}
\bibfield{author}{\bibinfo{person}{James~C. Davis}, \bibinfo{person}{Christy~A.
  Coghlan}, \bibinfo{person}{Francisco Servant}, {and}
  \bibinfo{person}{Dongyoon Lee}.} \bibinfo{year}{2018}\natexlab{}.
\newblock \showarticletitle{The impact of regular expression denial of service
  (ReDoS) in practice: an empirical study at the ecosystem scale}. In
  \bibinfo{booktitle}{\emph{Proceedings of the 2018 {ACM} Joint Meeting on
  European Software Engineering Conference and Symposium on the Foundations of
  Software Engineering, {ESEC/SIGSOFT} {FSE} 2018}}.
  \bibinfo{publisher}{{ACM}}, \bibinfo{pages}{246--256}.
\newblock
\href{https://doi.org/10.1145/3236024.3236027}{doi:\nolinkurl{10.1145/3236024.3236027}}


\bibitem[Davis et~al\mbox{.}(2021)]%
        {lingua_franca}
\bibfield{author}{\bibinfo{person}{James~C. Davis}, \bibinfo{person}{Louis~G.
  {Michael IV}}, \bibinfo{person}{Christy~A. Coghlan},
  \bibinfo{person}{Francisco Servant}, {and} \bibinfo{person}{Dongyoon Lee}.}
  \bibinfo{year}{2021}\natexlab{}.
\newblock \showarticletitle{Why Aren't Regular Expressions a Lingua Franca? An
  Empirical Study on the Re-use and Portability of Regular Expressions}.
\newblock  (\bibinfo{year}{2021}).
\newblock
\showeprint[arXiv]{2105.04397}


\bibitem[De~Santo et~al\mbox{.}(2024)]%
        {Warblre}
\bibfield{author}{\bibinfo{person}{No{\'{e}} De~Santo},
  \bibinfo{person}{Aur{\`{e}}le Barri{\`{e}}re}, {and}
  \bibinfo{person}{Cl{\'{e}}ment Pit{-}Claudel}.}
  \bibinfo{year}{2024}\natexlab{}.
\newblock \showarticletitle{A Coq Mechanization of JavaScript Regular
  Expression Semantics}.
\newblock \bibinfo{journal}{\emph{Proc. {ACM} Program. Lang.}}
  \bibinfo{volume}{8}, \bibinfo{number}{{ICFP}} (\bibinfo{year}{2024}),
  \bibinfo{pages}{1003--1031}.
\newblock
\href{https://doi.org/10.1145/3674666}{doi:\nolinkurl{10.1145/3674666}}


\bibitem[Deng et~al\mbox{.}(2026)]%
        {js_compclass}
\bibfield{author}{\bibinfo{person}{Victor Deng}, \bibinfo{person}{Aurèle
  Barrière}, {and} \bibinfo{person}{Clément Pit-Claudel}.}
  \bibinfo{year}{2026}\natexlab{}.
\newblock \bibinfo{title}{On the computational complexity of JavaScript regex
  matching}.
\newblock
\showeprint[arxiv]{2603.26139}~[cs.PL]
\urldef\tempurl%
\url{https://arxiv.org/abs/2603.26139}
\showURL{%
\tempurl}


\bibitem[{ECMA}(2026)]%
        {ecma_2026}
\bibfield{author}{\bibinfo{person}{{ECMA}}.} \bibinfo{year}{2026}\natexlab{}.
\newblock \bibinfo{title}{ECMA-262, 17th edition: ECMAScript® 2026 Language
  Specification}.
\newblock
\urldef\tempurl%
\url{https://262.ecma-international.org/17.0/}
\showURL{%
\tempurl}


\bibitem[Egolf et~al\mbox{.}(2021)]%
        {verbatim}
\bibfield{author}{\bibinfo{person}{Derek Egolf}, \bibinfo{person}{Sam Lasser},
  {and} \bibinfo{person}{Kathleen Fisher}.} \bibinfo{year}{2021}\natexlab{}.
\newblock \showarticletitle{Verbatim: {A} Verified Lexer Generator}. In
  \bibinfo{booktitle}{\emph{{IEEE} Security and Privacy Workshops, {SP}
  Workshops 2021, San Francisco, CA, USA, May 27, 2021}}.
  \bibinfo{publisher}{{IEEE}}, \bibinfo{pages}{92--100}.
\newblock
\href{https://doi.org/10.1109/SPW53761.2021.00022}{doi:\nolinkurl{10.1109/SPW53761.2021.00022}}


\bibitem[Egolf et~al\mbox{.}(2022)]%
        {verbatim_pp}
\bibfield{author}{\bibinfo{person}{Derek Egolf}, \bibinfo{person}{Sam Lasser},
  {and} \bibinfo{person}{Kathleen Fisher}.} \bibinfo{year}{2022}\natexlab{}.
\newblock \showarticletitle{Verbatim++: verified, optimized, and semantically
  rich lexing with derivatives}. In \bibinfo{booktitle}{\emph{{CPP} '22: 11th
  {ACM} {SIGPLAN} International Conference on Certified Programs and Proofs,
  Philadelphia, PA, USA, January 17 - 18, 2022}},
  \bibfield{editor}{\bibinfo{person}{Andrei Popescu} {and}
  \bibinfo{person}{Steve Zdancewic}} (Eds.). \bibinfo{publisher}{{ACM}},
  \bibinfo{pages}{27--39}.
\newblock
\href{https://doi.org/10.1145/3497775.3503694}{doi:\nolinkurl{10.1145/3497775.3503694}}


\bibitem[Erbsen et~al\mbox{.}(2021)]%
        {erbsenIntegrationVerificationSoftware2021}
\bibfield{author}{\bibinfo{person}{Andres Erbsen}, \bibinfo{person}{Samuel
  Gruetter}, \bibinfo{person}{Joonwon Choi}, \bibinfo{person}{Clark Wood},
  {and} \bibinfo{person}{Adam Chlipala}.} \bibinfo{year}{2021}\natexlab{}.
\newblock \showarticletitle{Integration Verification across Software and
  Hardware for a Simple Embedded System}. In
  \bibinfo{booktitle}{\emph{Proceedings of the 42nd {{ACM SIGPLAN International
  Conference}} on {{Programming Language Design}} and {{Implementation}}}}.
  \bibinfo{publisher}{ACM}, \bibinfo{address}{Virtual Canada},
  \bibinfo{pages}{604--619}.
\newblock
\showISBNx{978-1-4503-8391-2}
\href{https://doi.org/10.1145/3453483.3454065}{doi:\nolinkurl{10.1145/3453483.3454065}}


\bibitem[Fort et~al\mbox{.}(2025)]%
        {gallinac}
\bibfield{author}{\bibinfo{person}{Frédéric Fort}, \bibinfo{person}{David
  Nowak}, {and} \bibinfo{person}{Vlad Rusu}.} \bibinfo{year}{2025}\natexlab{}.
\newblock \showarticletitle{Pleasant Imperative Program Proofs with GallinaC}.
\newblock \bibinfo{journal}{\emph{Electronic Proceedings in Theoretical
  Computer Science}}  \bibinfo{volume}{427} (\bibinfo{date}{Sept.}
  \bibinfo{year}{2025}), \bibinfo{pages}{24–32}.
\newblock
\showISSN{2075-2180}
\href{https://doi.org/10.4204/EPTCS.427.2}{doi:\nolinkurl{10.4204/EPTCS.427.2}}


\bibitem[Fujinami and Hasuo(2024)]%
        {memo_atomic_groups}
\bibfield{author}{\bibinfo{person}{Hiroya Fujinami} {and}
  \bibinfo{person}{Ichiro Hasuo}.} \bibinfo{year}{2024}\natexlab{}.
\newblock \showarticletitle{Efficient Matching with Memoization for Regexes
  with Look-around and Atomic Grouping}. In
  \bibinfo{booktitle}{\emph{Programming Languages and Systems - 33rd European
  Symposium on Programming, {ESOP} 2024, Held as Part of the European Joint
  Conferences on Theory and Practice of Software, {ETAPS} 2024, Luxembourg
  City, Luxembourg, April 6-11, 2024, Proceedings, Part {II}}}
  \emph{(\bibinfo{series}{Lecture Notes in Computer Science},
  Vol.~\bibinfo{volume}{14577})}, \bibfield{editor}{\bibinfo{person}{Stephanie
  Weirich}} (Ed.). \bibinfo{publisher}{Springer}, \bibinfo{pages}{90--118}.
\newblock
\href{https://doi.org/10.1007/978-3-031-57267-8\_4}{doi:\nolinkurl{10.1007/978-3-031-57267-8\_4}}


\bibitem[Gallant(2014)]%
        {rust_regex}
\bibfield{author}{\bibinfo{person}{Andrew Gallant}.}
  \bibinfo{year}{2014}\natexlab{}.
\newblock \bibinfo{title}{Crate {regex}: {An} implementation of regular
  expressions for {Rust}}.
\newblock \bibinfo{howpublished}{\url{https://docs.rs/regex/latest/regex/}}.
\newblock


\bibitem[Gallant(2023a)]%
        {rebar}
\bibfield{author}{\bibinfo{person}{Andrew Gallant}.}
  \bibinfo{year}{2023}\natexlab{a}.
\newblock \bibinfo{title}{Rebar: A biased barometer for gauging the relative
  speed of some regex engines on a curated set of tasks.}
\newblock \bibinfo{howpublished}{\url{https://github.com/BurntSushi/rebar}}.
\newblock


\bibitem[Gallant(2023b)]%
        {rust_regex_internals}
\bibfield{author}{\bibinfo{person}{Andrew Gallant}.}
  \bibinfo{year}{2023}\natexlab{b}.
\newblock \bibinfo{title}{Regex engine internals as a library}.
\newblock
  \bibinfo{howpublished}{\url{https://burntsushi.net/regex-internals/}}.
\newblock


\bibitem[Go(2026)]%
        {go_regexp}
\bibfield{author}{\bibinfo{person}{Go}.} \bibinfo{year}{2026}\natexlab{}.
\newblock \bibinfo{title}{GO Regexp package}.
\newblock \bibinfo{howpublished}{\url{https://pkg.go.dev/regexp}}.
\newblock


\bibitem[{Google}(2010)]%
        {re2}
\bibfield{author}{\bibinfo{person}{{Google}}.} \bibinfo{year}{2010}\natexlab{}.
\newblock \bibinfo{title}{{RE2}: {A} fast, safe, thread-friendly alternative to
  backtracking regular expression engines like those used in PCRE, Perl, and
  Python}.
\newblock \bibinfo{howpublished}{\url{https://github.com/google/re2}}.
\newblock


\bibitem[Gruetter(2025)]%
        {Gruetter_2025}
\bibfield{author}{\bibinfo{person}{Samuel Gruetter}.}
  \bibinfo{year}{2025}\natexlab{}.
\newblock \emph{\bibinfo{title}{Techniques for Foundational End-to-End
  Verification of Systems Stacks}}.
\newblock \bibinfo{thesistype}{Ph.\,D. Dissertation}.
  \bibinfo{school}{Massachusetts Institute of Technology}.
\newblock
\urldef\tempurl%
\url{https://hdl.handle.net/1721.1/158951}
\showURL{%
\tempurl}


\bibitem[Hardin(2020)]%
        {verified_components}
\bibfield{author}{\bibinfo{person}{David~S. Hardin}.}
  \bibinfo{year}{2020}\natexlab{}.
\newblock \showarticletitle{Synthesis of Verified Architectural Components for
  Critical Systems Hosted on a Verified Microkernel}. In
  \bibinfo{booktitle}{\emph{53rd Hawaii International Conference on System
  Sciences, {HICSS} 2020, Maui, Hawaii, USA, January 7-10, 2020}}.
  \bibinfo{publisher}{ScholarSpace}, \bibinfo{pages}{1--10}.
\newblock
\urldef\tempurl%
\url{https://hdl.handle.net/10125/64521}
\showURL{%
\tempurl}


\bibitem[Hol{\'{\i}}k et~al\mbox{.}(2023)]%
        {synchronizing_counting}
\bibfield{author}{\bibinfo{person}{Luk{\'{a}}s Hol{\'{\i}}k},
  \bibinfo{person}{Juraj S{\'{\i}}c}, \bibinfo{person}{Lenka Turonov{\'{a}}},
  {and} \bibinfo{person}{Tom{\'{a}}s Vojnar}.} \bibinfo{year}{2023}\natexlab{}.
\newblock \showarticletitle{Fast Matching of Regular Patterns with
  Synchronizing Counting}. In \bibinfo{booktitle}{\emph{Foundations of Software
  Science and Computation Structures - 26th International Conference, FoSSaCS
  2023, Held as Part of the European Joint Conferences on Theory and Practice
  of Software, {ETAPS} 2023, Paris, France, April 22-27, 2023, Proceedings}}
  \emph{(\bibinfo{series}{Lecture Notes in Computer Science},
  Vol.~\bibinfo{volume}{13992})}, \bibfield{editor}{\bibinfo{person}{Orna
  Kupferman} {and} \bibinfo{person}{Pawel Sobocinski}} (Eds.).
  \bibinfo{publisher}{Springer}, \bibinfo{pages}{392--412}.
\newblock
\href{https://doi.org/10.1007/978-3-031-30829-1\_19}{doi:\nolinkurl{10.1007/978-3-031-30829-1\_19}}


\bibitem[Jung et~al\mbox{.}(2018)]%
        {Iris}
\bibfield{author}{\bibinfo{person}{Ralf Jung}, \bibinfo{person}{Robbert
  Krebbers}, \bibinfo{person}{Jacques-Henri Jourdan}, \bibinfo{person}{Aleš
  Bizjak}, \bibinfo{person}{Lars Birkedal}, {and} \bibinfo{person}{Derek
  Dreyer}.} \bibinfo{year}{2018}\natexlab{}.
\newblock \showarticletitle{Iris from the ground up: A modular foundation for
  higher-order concurrent separation logic}.
\newblock \bibinfo{journal}{\emph{Journal of Functional Programming}}
  \bibinfo{volume}{28} (\bibinfo{year}{2018}), \bibinfo{pages}{e20}.
\newblock
\showISSN{0956-7968, 1469-7653}
\href{https://doi.org/10.1017/S0956796818000151}{doi:\nolinkurl{10.1017/S0956796818000151}}


\bibitem[Korban et~al\mbox{.}(2026)]%
        {imp_bootstrap}
\bibfield{author}{\bibinfo{person}{Kacper~F. Korban},
  \bibinfo{person}{Magnus~O. Myreen}, {and} \bibinfo{person}{Clément
  Pit-Claudel}.} \bibinfo{year}{2026}\natexlab{}.
\newblock \bibinfo{title}{Verified Bootstrapping of a Compiler for an
  Imperative Language}.
\newblock
\urldef\tempurl%
\url{https://github.com/myreen/imp_bootstrap}
\showURL{%
\tempurl}


\bibitem[Kumabe and Uezato(2026)]%
        {complexity_backref}
\bibfield{author}{\bibinfo{person}{Soh Kumabe} {and} \bibinfo{person}{Yuya
  Uezato}.} \bibinfo{year}{2026}\natexlab{}.
\newblock \bibinfo{title}{On the Complexity of the Matching Problem of Regular
  Expressions with Backreferences}.
\newblock
\showeprint[arxiv]{2605.07289}~[cs.DS]
\urldef\tempurl%
\url{https://arxiv.org/abs/2605.07289}
\showURL{%
\tempurl}


\bibitem[Kumar et~al\mbox{.}(2014)]%
        {cakeml}
\bibfield{author}{\bibinfo{person}{Ramana Kumar}, \bibinfo{person}{Magnus~O.
  Myreen}, \bibinfo{person}{Michael Norrish}, {and} \bibinfo{person}{Scott
  Owens}.} \bibinfo{year}{2014}\natexlab{}.
\newblock \showarticletitle{CakeML: a verified implementation of ML}. In
  \bibinfo{booktitle}{\emph{Proceedings of the 41st ACM SIGPLAN-SIGACT
  Symposium on Principles of Programming Languages}} (San Diego, California,
  USA) \emph{(\bibinfo{series}{POPL '14})}. \bibinfo{publisher}{Association for
  Computing Machinery}, \bibinfo{address}{New York, NY, USA},
  \bibinfo{pages}{179–191}.
\newblock
\showISBNx{9781450325448}
\href{https://doi.org/10.1145/2535838.2535841}{doi:\nolinkurl{10.1145/2535838.2535841}}


\bibitem[Lammich(2019a)]%
        {imperative_hol_to_llvm}
\bibfield{author}{\bibinfo{person}{Peter Lammich}.}
  \bibinfo{year}{2019}\natexlab{a}.
\newblock \showarticletitle{{Generating Verified LLVM from Isabelle/HOL}}. In
  \bibinfo{booktitle}{\emph{10th International Conference on Interactive
  Theorem Proving (ITP 2019)}} \emph{(\bibinfo{series}{Leibniz International
  Proceedings in Informatics (LIPIcs)}, Vol.~\bibinfo{volume}{141})},
  \bibfield{editor}{\bibinfo{person}{John Harrison}, \bibinfo{person}{John
  O'Leary}, {and} \bibinfo{person}{Andrew Tolmach}} (Eds.).
  \bibinfo{publisher}{Schloss Dagstuhl -- Leibniz-Zentrum f{\"u}r Informatik},
  \bibinfo{address}{Dagstuhl, Germany}, \bibinfo{pages}{22:1--22:19}.
\newblock
\showISBNx{978-3-95977-122-1}
\showISSN{1868-8969}
\href{https://doi.org/10.4230/LIPIcs.ITP.2019.22}{doi:\nolinkurl{10.4230/LIPIcs.ITP.2019.22}}


\bibitem[Lammich(2019b)]%
        {lammichRefinementImperativeHOL2019}
\bibfield{author}{\bibinfo{person}{Peter Lammich}.}
  \bibinfo{year}{2019}\natexlab{b}.
\newblock \showarticletitle{Refinement to {{Imperative HOL}}}.
\newblock \bibinfo{journal}{\emph{Journal of Automated Reasoning}}
  \bibinfo{volume}{62}, \bibinfo{number}{4} (\bibinfo{date}{April}
  \bibinfo{year}{2019}), \bibinfo{pages}{481--503}.
\newblock
\showISSN{1573-0670}
\href{https://doi.org/10.1007/s10817-017-9437-1}{doi:\nolinkurl{10.1007/s10817-017-9437-1}}


\bibitem[Leroy(2009)]%
        {Leroy_2009}
\bibfield{author}{\bibinfo{person}{Xavier Leroy}.}
  \bibinfo{year}{2009}\natexlab{}.
\newblock \showarticletitle{A Formally Verified Compiler Back-end}.
\newblock \bibinfo{journal}{\emph{Journal of Automated Reasoning}}
  \bibinfo{volume}{43}, \bibinfo{number}{4} (\bibinfo{date}{Dec.}
  \bibinfo{year}{2009}), \bibinfo{pages}{363–446}.
\newblock
\showISSN{1573-0670}
\href{https://doi.org/10.1007/s10817-009-9155-4}{doi:\nolinkurl{10.1007/s10817-009-9155-4}}


\bibitem[Loring et~al\mbox{.}(2019)]%
        {expose}
\bibfield{author}{\bibinfo{person}{Blake Loring}, \bibinfo{person}{Duncan
  Mitchell}, {and} \bibinfo{person}{Johannes Kinder}.}
  \bibinfo{year}{2019}\natexlab{}.
\newblock \showarticletitle{Sound Regular Expression Semantics for Dynamic
  Symbolic Execution of {JavaScript}}. In \bibinfo{booktitle}{\emph{Proceedings
  of the 40th {ACM} {SIGPLAN} Conference on Programming Language Design and
  Implementation, {PLDI} 2019, Phoenix, AZ, USA, June 22-26, 2019}},
  \bibfield{editor}{\bibinfo{person}{Kathryn~S. McKinley} {and}
  \bibinfo{person}{Kathleen Fisher}} (Eds.). \bibinfo{publisher}{{ACM}},
  \bibinfo{pages}{425--438}.
\newblock
\href{https://doi.org/10.1145/3314221.3314645}{doi:\nolinkurl{10.1145/3314221.3314645}}


\bibitem[Mamouras and Chattopadhyay(2024)]%
        {efficient_lookarounds}
\bibfield{author}{\bibinfo{person}{Konstantinos Mamouras} {and}
  \bibinfo{person}{Agnishom Chattopadhyay}.} \bibinfo{year}{2024}\natexlab{}.
\newblock \showarticletitle{Efficient Matching of Regular Expressions with
  Lookaround Assertions}.
\newblock \bibinfo{journal}{\emph{Proc. {ACM} Program. Lang.}}
  \bibinfo{volume}{8}, \bibinfo{number}{{POPL}} (\bibinfo{year}{2024}),
  \bibinfo{pages}{2761--2791}.
\newblock
\href{https://doi.org/10.1145/3632934}{doi:\nolinkurl{10.1145/3632934}}


\bibitem[Melquiond and Moreau(2024)]%
        {capla}
\bibfield{author}{\bibinfo{person}{Guillaume Melquiond} {and}
  \bibinfo{person}{Josu{\'e} Moreau}.} \bibinfo{year}{2024}\natexlab{}.
\newblock \showarticletitle{A Safe Low-Level Language for Computer Algebra and
  Its Formally Verified Compiler}.
\newblock \bibinfo{journal}{\emph{Proc. ACM Program. Lang.}}
  \bibinfo{volume}{8}, \bibinfo{number}{ICFP}, Article \bibinfo{articleno}{240}
  (\bibinfo{date}{Aug.} \bibinfo{year}{2024}), \bibinfo{numpages}{26}~pages.
\newblock
\href{https://doi.org/10.1145/3674629}{doi:\nolinkurl{10.1145/3674629}}


\bibitem[Moseley et~al\mbox{.}(2023)]%
        {dotnet_pldi}
\bibfield{author}{\bibinfo{person}{Dan Moseley}, \bibinfo{person}{Mario
  Nishio}, \bibinfo{person}{Jose~Perez Rodriguez}, \bibinfo{person}{Olli
  Saarikivi}, \bibinfo{person}{Stephen Toub}, \bibinfo{person}{Margus Veanes},
  \bibinfo{person}{Tiki Wan}, {and} \bibinfo{person}{Eric Xu}.}
  \bibinfo{year}{2023}\natexlab{}.
\newblock \showarticletitle{Derivative Based Nonbacktracking Real-World Regex
  Matching with Backtracking Semantics}.
\newblock \bibinfo{journal}{\emph{Proc. {ACM} Program. Lang.}}
  \bibinfo{volume}{7}, \bibinfo{number}{{PLDI}} (\bibinfo{year}{2023}),
  \bibinfo{pages}{1026--1049}.
\newblock
\href{https://doi.org/10.1145/3591262}{doi:\nolinkurl{10.1145/3591262}}


\bibitem[Muła(2017)]%
        {mula_simd_string_search}
\bibfield{author}{\bibinfo{person}{Wojciech Muła}.}
  \bibinfo{year}{2017}\natexlab{}.
\newblock \bibinfo{title}{SIMD-friendly algorithms for substring searching}.
\newblock
  \bibinfo{howpublished}{\url{http://0x80.pl/notesen/2016-11-28-simd-strfind.html}}.
\newblock


\bibitem[Myreen and Owens(2014)]%
        {MYREEN_OWENS_2014}
\bibfield{author}{\bibinfo{person}{Magnus~O. Myreen} {and}
  \bibinfo{person}{Scott Owens}.} \bibinfo{year}{2014}\natexlab{}.
\newblock \showarticletitle{Proof-producing translation of higher-order logic
  into pure and stateful ML}.
\newblock \bibinfo{journal}{\emph{Journal of Functional Programming}}
  \bibinfo{volume}{24}, \bibinfo{number}{2–3} (\bibinfo{year}{2014}),
  \bibinfo{pages}{284–315}.
\newblock
\href{https://doi.org/10.1017/S0956796813000282}{doi:\nolinkurl{10.1017/S0956796813000282}}


\bibitem[Nipkow(1998)]%
        {nipkow_lexical}
\bibfield{author}{\bibinfo{person}{Tobias Nipkow}.}
  \bibinfo{year}{1998}\natexlab{}.
\newblock \showarticletitle{Verified Lexical Analysis}. In
  \bibinfo{booktitle}{\emph{Theorem Proving in Higher Order Logics, 11th
  International Conference, TPHOLs'98, Canberra, Australia, September 27 -
  October 1, 1998, Proceedings}} \emph{(\bibinfo{series}{Lecture Notes in
  Computer Science}, Vol.~\bibinfo{volume}{1479})},
  \bibfield{editor}{\bibinfo{person}{Jim Grundy} {and}
  \bibinfo{person}{Malcolm~C. Newey}} (Eds.). \bibinfo{publisher}{Springer},
  \bibinfo{pages}{1--15}.
\newblock
\href{https://doi.org/10.1007/BFB0055126}{doi:\nolinkurl{10.1007/BFB0055126}}


\bibitem[Nipkow et~al\mbox{.}(2002)]%
        {isabelle_hol}
\bibfield{editor}{\bibinfo{person}{Tobias Nipkow}, \bibinfo{person}{Markus
  Wenzel}, {and} \bibinfo{person}{Lawrence~C. Paulson}} (Eds.).
  \bibinfo{year}{2002}\natexlab{}.
\newblock \bibinfo{booktitle}{\emph{Isabelle/HOL}}. \bibinfo{series}{Lecture
  Notes in Computer Science}, Vol.~\bibinfo{volume}{2283}.
\newblock \bibinfo{publisher}{Springer}, \bibinfo{address}{Berlin, Heidelberg}.
\newblock
\showISBNx{978-3-540-43376-7}
\href{https://doi.org/10.1007/3-540-45949-9}{doi:\nolinkurl{10.1007/3-540-45949-9}}


\bibitem[O'Connor et~al\mbox{.}(2016)]%
        {cogent}
\bibfield{author}{\bibinfo{person}{Liam O'Connor}, \bibinfo{person}{Christine
  Rizkallah}, \bibinfo{person}{Zilin Chen}, \bibinfo{person}{Sidney Amani},
  \bibinfo{person}{Japheth Lim}, \bibinfo{person}{Yutaka Nagashima},
  \bibinfo{person}{Thomas Sewell}, \bibinfo{person}{Alex Hixon},
  \bibinfo{person}{Gabriele Keller}, \bibinfo{person}{Toby Murray}, {and}
  \bibinfo{person}{Gerwin Klein}.} \bibinfo{year}{2016}\natexlab{}.
\newblock \showarticletitle{COGENT: Certified Compilation for a Functional
  Systems Language}.
\newblock  (\bibinfo{date}{01} \bibinfo{year}{2016}).
\newblock
\href{https://doi.org/10.48550/arXiv.1601.05520}{doi:\nolinkurl{10.48550/arXiv.1601.05520}}


\bibitem[Ouedraogo et~al\mbox{.}(2024)]%
        {coqlex}
\bibfield{author}{\bibinfo{person}{Wendlasida Ouedraogo},
  \bibinfo{person}{Gabriel Scherer}, {and} \bibinfo{person}{Lutz
  Stra{\ss}burger}.} \bibinfo{year}{2024}\natexlab{}.
\newblock \showarticletitle{Coqlex: Generating Formally Verified Lexers}.
\newblock \bibinfo{journal}{\emph{Art Sci. Eng. Program.}} \bibinfo{volume}{8},
  \bibinfo{number}{1} (\bibinfo{year}{2024}).
\newblock
\href{https://doi.org/10.22152/PROGRAMMING-JOURNAL.ORG/2024/8/3}{doi:\nolinkurl{10.22152/PROGRAMMING-JOURNAL.ORG/2024/8/3}}


\bibitem[Pan(2026)]%
        {lean_regex}
\bibfield{author}{\bibinfo{person}{Yulu Pan}.} \bibinfo{year}{2026}\natexlab{}.
\newblock \bibinfo{title}{Lean-regex}.
\newblock \bibinfo{howpublished}{https://github.com/pandaman64/lean-regex}.
\newblock


\bibitem[Perry(2025)]%
        {perry_derivatives}
\bibfield{author}{\bibinfo{person}{Keegan~Kyle Perry}.}
  \bibinfo{year}{2025}\natexlab{}.
\newblock \emph{\bibinfo{title}{Verified Derivative-Based Regular Expression
  Matching}}.
\newblock \bibinfo{thesistype}{Master's\ thesis}.
  \bibinfo{school}{Stellenbosch: Stellenbosch University}.
\newblock


\bibitem[Pit-Claudel et~al\mbox{.}(2022)]%
        {Rupicola}
\bibfield{author}{\bibinfo{person}{Cl{\'e}ment Pit-Claudel},
  \bibinfo{person}{Jade Philipoom}, \bibinfo{person}{Dustin Jamner},
  \bibinfo{person}{Andres Erbsen}, {and} \bibinfo{person}{Adam Chlipala}.}
  \bibinfo{year}{2022}\natexlab{}.
\newblock \showarticletitle{Relational compilation for performance-critical
  applications: extensible proof-producing translation of functional models
  into low-level code}. In \bibinfo{booktitle}{\emph{Proceedings of the 43rd
  ACM SIGPLAN International Conference on Programming Language Design and
  Implementation}} (San Diego, CA, USA) \emph{(\bibinfo{series}{PLDI 2022})}.
  \bibinfo{publisher}{Association for Computing Machinery},
  \bibinfo{address}{New York, NY, USA}, \bibinfo{pages}{918–933}.
\newblock
\showISBNx{9781450392655}
\href{https://doi.org/10.1145/3519939.3523706}{doi:\nolinkurl{10.1145/3519939.3523706}}


\bibitem[Pit-Claudel et~al\mbox{.}(2020)]%
        {IJCAR20}
\bibfield{author}{\bibinfo{person}{Clément Pit-Claudel}, \bibinfo{person}{Peng
  Wang}, \bibinfo{person}{Benjamin Delaware}, \bibinfo{person}{Jason Gross},
  {and} \bibinfo{person}{Adam Chlipala}.} \bibinfo{year}{2020}\natexlab{}.
\newblock \showarticletitle{Extensible Extraction of Efficient Imperative
  Programs with Foreign Functions, Manually Managed Memory, and Proofs}. In
  \bibinfo{booktitle}{\emph{Proceedings of the 10th International Joint
  Conference on Automated Reasoning}} (Paris, France)
  \emph{(\bibinfo{series}{{IJCAR} 2020}, Vol.~\bibinfo{volume}{12167})},
  \bibfield{editor}{\bibinfo{person}{Nicolas Peltier} {and}
  \bibinfo{person}{Viorica Sofronie-Stokkermans}} (Eds.).
  \bibinfo{publisher}{Springer International Publishing},
  \bibinfo{pages}{119--137}.
\newblock
\showISBNx{978-3-030-51054-1}
\href{https://doi.org/10.1007/978-3-030-51054-1_7}{doi:\nolinkurl{10.1007/978-3-030-51054-1_7}}


\bibitem[Protzenko et~al\mbox{.}(2017)]%
        {karamel}
\bibfield{author}{\bibinfo{person}{Jonathan Protzenko},
  \bibinfo{person}{Jean-Karim Zinzindohoué}, \bibinfo{person}{Aseem Rastogi},
  \bibinfo{person}{Tahina Ramananandro}, \bibinfo{person}{Peng Wang},
  \bibinfo{person}{Santiago Zanella-Béguelin}, \bibinfo{person}{Antoine
  Delignat-Lavaud}, \bibinfo{person}{Cătălin Hriţcu},
  \bibinfo{person}{Karthikeyan Bhargavan}, \bibinfo{person}{Cédric Fournet},
  {and} \bibinfo{person}{Nikhil Swamy}.} \bibinfo{year}{2017}\natexlab{}.
\newblock \showarticletitle{Verified low-level programming embedded in F*}.
\newblock \bibinfo{journal}{\emph{Proceedings of the ACM on Programming
  Languages}} \bibinfo{volume}{1}, \bibinfo{number}{ICFP} (\bibinfo{date}{Aug.}
  \bibinfo{year}{2017}), \bibinfo{pages}{17:1--17:29}.
\newblock
\href{https://doi.org/10.1145/3110261}{doi:\nolinkurl{10.1145/3110261}}


\bibitem[Ribeiro and Bois(2017)]%
        {certified_bitcoded}
\bibfield{author}{\bibinfo{person}{Rodrigo~Geraldo Ribeiro} {and}
  \bibinfo{person}{Andr{\'{e}} Rauber~Du Bois}.}
  \bibinfo{year}{2017}\natexlab{}.
\newblock \showarticletitle{Certified Bit-Coded Regular Expression Parsing}. In
  \bibinfo{booktitle}{\emph{Proceedings of the 21st Brazilian Symposium on
  Programming Languages, {SBLP} 2017, Fortaleza, CE, Brazil, September 21-22,
  2017}}, \bibfield{editor}{\bibinfo{person}{Fabio Mascarenhas}} (Ed.).
  \bibinfo{publisher}{{ACM}}, \bibinfo{pages}{4:1--4:8}.
\newblock
\href{https://doi.org/10.1145/3125374.3125381}{doi:\nolinkurl{10.1145/3125374.3125381}}


\bibitem[Sammler et~al\mbox{.}(2021)]%
        {RefinedC}
\bibfield{author}{\bibinfo{person}{Michael Sammler}, \bibinfo{person}{Rodolphe
  Lepigre}, \bibinfo{person}{Robbert Krebbers}, \bibinfo{person}{Kayvan
  Memarian}, \bibinfo{person}{Derek Dreyer}, {and} \bibinfo{person}{Deepak
  Garg}.} \bibinfo{year}{2021}\natexlab{}.
\newblock \showarticletitle{RefinedC: automating the foundational verification
  of C code with refined ownership types}. In
  \bibinfo{booktitle}{\emph{Proceedings of the 42nd ACM SIGPLAN International
  Conference on Programming Language Design and Implementation}} (Virtual,
  Canada) \emph{(\bibinfo{series}{PLDI 2021})}. \bibinfo{publisher}{Association
  for Computing Machinery}, \bibinfo{address}{New York, NY, USA},
  \bibinfo{pages}{158–174}.
\newblock
\showISBNx{9781450383912}
\href{https://doi.org/10.1145/3453483.3454036}{doi:\nolinkurl{10.1145/3453483.3454036}}


\bibitem[Slind and Norrish(2008)]%
        {slindBriefOverviewHOL42008}
\bibfield{author}{\bibinfo{person}{Konrad Slind} {and} \bibinfo{person}{Michael
  Norrish}.} \bibinfo{year}{2008}\natexlab{}.
\newblock \showarticletitle{A {{Brief Overview}} of {{HOL4}}}. In
  \bibinfo{booktitle}{\emph{Theorem {{Proving}} in {{Higher Order Logics}}}},
  \bibfield{editor}{\bibinfo{person}{Otmane~Ait Mohamed},
  \bibinfo{person}{C{\'e}sar Mu{\~n}oz}, {and} \bibinfo{person}{Sofi{\`e}ne
  Tahar}} (Eds.). \bibinfo{publisher}{Springer}, \bibinfo{address}{Berlin,
  Heidelberg}, \bibinfo{pages}{28--32}.
\newblock
\showISBNx{978-3-540-71067-7}
\href{https://doi.org/10.1007/978-3-540-71067-7_6}{doi:\nolinkurl{10.1007/978-3-540-71067-7_6}}


\bibitem[Staicu and Pradel(2018)]%
        {freezing_the_web}
\bibfield{author}{\bibinfo{person}{Cristian{-}Alexandru Staicu} {and}
  \bibinfo{person}{Michael Pradel}.} \bibinfo{year}{2018}\natexlab{}.
\newblock \showarticletitle{Freezing the Web: {A} Study of {ReDoS}
  Vulnerabilities in {JavaScript}-based Web Servers}. In
  \bibinfo{booktitle}{\emph{27th {USENIX} Security Symposium, {USENIX} Security
  2018, Baltimore, MD, USA, August 15-17, 2018}},
  \bibfield{editor}{\bibinfo{person}{William Enck} {and}
  \bibinfo{person}{Adrienne~Porter Felt}} (Eds.). \bibinfo{publisher}{{USENIX}
  Association}, \bibinfo{pages}{361--376}.
\newblock
\urldef\tempurl%
\url{https://www.usenix.org/conference/usenixsecurity18/presentation/staicu}
\showURL{%
\tempurl}


\bibitem[Swamy et~al\mbox{.}(2016)]%
        {fstar}
\bibfield{author}{\bibinfo{person}{Nikhil Swamy}, \bibinfo{person}{C{\u a}t{\u
  a}lin Hri{\c t}cu}, \bibinfo{person}{Chantal Keller}, \bibinfo{person}{Aseem
  Rastogi}, \bibinfo{person}{Antoine Delignat-Lavaud}, \bibinfo{person}{Simon
  Forest}, \bibinfo{person}{Karthikeyan Bhargavan}, \bibinfo{person}{C{\'e}dric
  Fournet}, \bibinfo{person}{Pierre-Yves Strub}, \bibinfo{person}{Markulf
  Kohlweiss}, \bibinfo{person}{Jean-Karim Zinzindohoue}, {and}
  \bibinfo{person}{Santiago Zanella-B{\'e}guelin}.}
  \bibinfo{year}{2016}\natexlab{}.
\newblock \showarticletitle{Dependent types and multi-monadic effects in F*}.
  In \bibinfo{booktitle}{\emph{Proceedings of the 43rd Annual ACM
  SIGPLAN-SIGACT Symposium on Principles of Programming Languages}} (St.
  Petersburg, FL, USA) \emph{(\bibinfo{series}{POPL '16})}.
  \bibinfo{publisher}{Association for Computing Machinery},
  \bibinfo{address}{New York, NY, USA}, \bibinfo{pages}{256–270}.
\newblock
\showISBNx{9781450335492}
\href{https://doi.org/10.1145/2837614.2837655}{doi:\nolinkurl{10.1145/2837614.2837655}}


\bibitem[Tan and Urban(2023)]%
        {posix_verified}
\bibfield{author}{\bibinfo{person}{Chengsong Tan} {and}
  \bibinfo{person}{Christian Urban}.} \bibinfo{year}{2023}\natexlab{}.
\newblock \showarticletitle{{POSIX} Lexing with Bitcoded Derivatives}. In
  \bibinfo{booktitle}{\emph{14th International Conference on Interactive
  Theorem Proving, {ITP} 2023, Bia{\l}ystok, Poland, July 31 - August 4, 2023}}
  \emph{(\bibinfo{series}{LIPIcs}, Vol.~\bibinfo{volume}{268})},
  \bibfield{editor}{\bibinfo{person}{Adam Naumowicz} {and}
  \bibinfo{person}{Ren{\'{e}} Thiemann}} (Eds.). \bibinfo{publisher}{Schloss
  Dagstuhl - Leibniz-Zentrum f{\"{u}}r Informatik},
  \bibinfo{pages}{27:1--27:18}.
\newblock
\href{https://doi.org/10.4230/LIPICS.ITP.2023.27}{doi:\nolinkurl{10.4230/LIPICS.ITP.2023.27}}


\bibitem[Tan et~al\mbox{.}(2016)]%
        {cakeml_back}
\bibfield{author}{\bibinfo{person}{Yong~Kiam Tan}, \bibinfo{person}{Magnus~O.
  Myreen}, \bibinfo{person}{Ramana Kumar}, \bibinfo{person}{Anthony Fox},
  \bibinfo{person}{Scott Owens}, {and} \bibinfo{person}{Michael Norrish}.}
  \bibinfo{year}{2016}\natexlab{}.
\newblock \showarticletitle{A New Verified Compiler Backend for {CakeML}}. In
  \bibinfo{booktitle}{\emph{International Conference on Functional Programming
  ({ICFP})}}. \bibinfo{publisher}{ACM Press}, \bibinfo{pages}{60--73}.
\newblock
\href{https://doi.org/10.1145/2951913.2951924}{doi:\nolinkurl{10.1145/2951913.2951924}}
\newblock
\shownote{Invited to special issue of Journal of Functional Programming}.


\bibitem[Team(2025)]%
        {rocq}
\bibfield{author}{\bibinfo{person}{The Rocq~Development Team}.}
  \bibinfo{year}{2025}\natexlab{}.
\newblock \bibinfo{booktitle}{\emph{The Rocq Prover}}.
\newblock
\href{https://doi.org/10.5281/zenodo.15149629}{doi:\nolinkurl{10.5281/zenodo.15149629}}


\bibitem[Thompson(1968)]%
        {thompson68}
\bibfield{author}{\bibinfo{person}{Ken Thompson}.}
  \bibinfo{year}{1968}\natexlab{}.
\newblock \showarticletitle{Regular Expression Search Algorithm}.
\newblock \bibinfo{journal}{\emph{Commun. {ACM}}} \bibinfo{volume}{11},
  \bibinfo{number}{6} (\bibinfo{year}{1968}), \bibinfo{pages}{419--422}.
\newblock
\href{https://doi.org/10.1145/363347.363387}{doi:\nolinkurl{10.1145/363347.363387}}


\bibitem[Uezato(2024)]%
        {uezato_rewblk}
\bibfield{author}{\bibinfo{person}{Yuya Uezato}.}
  \bibinfo{year}{2024}\natexlab{}.
\newblock \showarticletitle{{Regular Expressions with Backreferences and
  Lookaheads Capture NLOG}}. In \bibinfo{booktitle}{\emph{51st International
  Colloquium on Automata, Languages, and Programming (ICALP 2024)}}
  \emph{(\bibinfo{series}{Leibniz International Proceedings in Informatics
  (LIPIcs)}, Vol.~\bibinfo{volume}{297})},
  \bibfield{editor}{\bibinfo{person}{Karl Bringmann}, \bibinfo{person}{Martin
  Grohe}, \bibinfo{person}{Gabriele Puppis}, {and} \bibinfo{person}{Ola
  Svensson}} (Eds.). \bibinfo{publisher}{Schloss Dagstuhl -- Leibniz-Zentrum
  f{\"u}r Informatik}, \bibinfo{address}{Dagstuhl, Germany},
  \bibinfo{pages}{155:1--155:20}.
\newblock
\showISBNx{978-3-95977-322-5}
\showISSN{1868-8969}
\href{https://doi.org/10.4230/LIPIcs.ICALP.2024.155}{doi:\nolinkurl{10.4230/LIPIcs.ICALP.2024.155}}


\bibitem[Urban(2023)]%
        {posix_lexing}
\bibfield{author}{\bibinfo{person}{Christian Urban}.}
  \bibinfo{year}{2023}\natexlab{}.
\newblock \showarticletitle{{POSIX} Lexing with Derivatives of Regular
  Expressions}.
\newblock \bibinfo{journal}{\emph{J. Autom. Reason.}} \bibinfo{volume}{67},
  \bibinfo{number}{3} (\bibinfo{year}{2023}), \bibinfo{pages}{24}.
\newblock
\href{https://doi.org/10.1007/S10817-023-09667-1}{doi:\nolinkurl{10.1007/S10817-023-09667-1}}


\bibitem[{V8}(2019)]%
        {v8_tier_up}
\bibfield{author}{\bibinfo{person}{{V8}}.} \bibinfo{year}{2019}\natexlab{}.
\newblock \bibinfo{title}{Improving {V8} regular expressions}.
\newblock \bibinfo{howpublished}{\url{https://v8.dev/blog/regexp-tier-up}}.
\newblock


\bibitem[{V8}(2021)]%
        {non_backtrack_v8}
\bibfield{author}{\bibinfo{person}{{V8}}.} \bibinfo{year}{2021}\natexlab{}.
\newblock \bibinfo{title}{An Additional Non-backtracking RegExp Engine}.
\newblock
  \bibinfo{howpublished}{\url{https://v8.dev/blog/non-backtracking-regexp}}.
\newblock


\bibitem[Varatalu et~al\mbox{.}(2025a)]%
        {resharp}
\bibfield{author}{\bibinfo{person}{Ian~Erik Varatalu}, \bibinfo{person}{Margus
  Veanes}, {and} \bibinfo{person}{Juhan~P. Ernits}.}
  \bibinfo{year}{2025}\natexlab{a}.
\newblock \showarticletitle{RE{\#}: High Performance Derivative-Based Regex
  Matching with Intersection, Complement, and Restricted Lookarounds}.
\newblock \bibinfo{journal}{\emph{Proc. {ACM} Program. Lang.}}
  \bibinfo{volume}{9}, \bibinfo{number}{{POPL}} (\bibinfo{year}{2025}),
  \bibinfo{pages}{1--32}.
\newblock
\href{https://doi.org/10.1145/3704837}{doi:\nolinkurl{10.1145/3704837}}


\bibitem[Varatalu et~al\mbox{.}(2025b)]%
        {extended_resharp}
\bibfield{author}{\bibinfo{person}{Ian~Erik Varatalu}, \bibinfo{person}{Margus
  Veanes}, \bibinfo{person}{Ekaterina Zhuchko}, {and} \bibinfo{person}{Juhan~P.
  Ernits}.} \bibinfo{year}{2025}\natexlab{b}.
\newblock \showarticletitle{Regex Decision Procedures in Extended RE{\#}}. In
  \bibinfo{booktitle}{\emph{Computer Aided Verification - 37th International
  Conference, {CAV} 2025, Zagreb, Croatia, July 23-25, 2025, Proceedings, Part
  {III}}} \emph{(\bibinfo{series}{Lecture Notes in Computer Science},
  Vol.~\bibinfo{volume}{15933})}, \bibfield{editor}{\bibinfo{person}{Ruzica
  Piskac} {and} \bibinfo{person}{Zvonimir Rakamaric}} (Eds.).
  \bibinfo{publisher}{Springer}, \bibinfo{pages}{106--129}.
\newblock
\href{https://doi.org/10.1007/978-3-031-98682-6\_7}{doi:\nolinkurl{10.1007/978-3-031-98682-6\_7}}


\bibitem[Wadler(1988)]%
        {deforestation}
\bibfield{author}{\bibinfo{person}{Philip Wadler}.}
  \bibinfo{year}{1988}\natexlab{}.
\newblock \showarticletitle{Deforestation: transforming programs to eliminate
  trees}.
\newblock \bibinfo{journal}{\emph{Theor. Comput. Sci.}} \bibinfo{volume}{73},
  \bibinfo{number}{2} (\bibinfo{date}{Jan.} \bibinfo{year}{1988}),
  \bibinfo{pages}{231–248}.
\newblock
\showISSN{0304-3975}
\href{https://doi.org/10.1016/0304-3975(90)90147-A}{doi:\nolinkurl{10.1016/0304-3975(90)90147-A}}


\bibitem[Wang et~al\mbox{.}(2019)]%
        {hyperscan}
\bibfield{author}{\bibinfo{person}{Xiang Wang}, \bibinfo{person}{Yang Hong},
  \bibinfo{person}{Harry Chang}, \bibinfo{person}{KyoungSoo Park},
  \bibinfo{person}{Geoff Langdale}, \bibinfo{person}{Jiayu Hu}, {and}
  \bibinfo{person}{Heqing Zhu}.} \bibinfo{year}{2019}\natexlab{}.
\newblock \showarticletitle{Hyperscan: {A} Fast Multi-pattern Regex Matcher for
  Modern CPUs}. In \bibinfo{booktitle}{\emph{16th {USENIX} Symposium on
  Networked Systems Design and Implementation, {NSDI} 2019, Boston, MA,
  February 26-28, 2019}}, \bibfield{editor}{\bibinfo{person}{Jay~R. Lorch}
  {and} \bibinfo{person}{Minlan Yu}} (Eds.). \bibinfo{publisher}{{USENIX}
  Association}, \bibinfo{pages}{631--648}.
\newblock
\urldef\tempurl%
\url{https://www.usenix.org/conference/nsdi19/presentation/wang-xiang}
\showURL{%
\tempurl}


\bibitem[Wojnarowski(2026)]%
        {prefix_verif}
\bibfield{author}{\bibinfo{person}{Marcin~Ludwik Wojnarowski}.}
  \bibinfo{year}{2026}\natexlab{}.
\newblock \emph{\bibinfo{title}{Verification of realistic regex matching}}.
\newblock Master's thesis. \bibinfo{school}{École Polytechnique Fédérale de
  Lausanne}, \bibinfo{address}{Lausanne}.
\newblock
\urldef\tempurl%
\url{https://infoscience.epfl.ch/handle/20.500.14299/261093}
\showURL{%
\tempurl}


\bibitem[Zhuchko et~al\mbox{.}(2024)]%
        {lean_lookarounds}
\bibfield{author}{\bibinfo{person}{Ekaterina Zhuchko}, \bibinfo{person}{Margus
  Veanes}, {and} \bibinfo{person}{Gabriel Ebner}.}
  \bibinfo{year}{2024}\natexlab{}.
\newblock \showarticletitle{Lean Formalization of Extended Regular Expression
  Matching with Lookarounds}. In \bibinfo{booktitle}{\emph{Proceedings of the
  13th {ACM} {SIGPLAN} International Conference on Certified Programs and
  Proofs, {CPP} 2024, London, UK, January 15-16, 2024}},
  \bibfield{editor}{\bibinfo{person}{Amin Timany}, \bibinfo{person}{Dmitriy
  Traytel}, \bibinfo{person}{Brigitte Pientka}, {and} \bibinfo{person}{Sandrine
  Blazy}} (Eds.). \bibinfo{publisher}{{ACM}}, \bibinfo{pages}{118--131}.
\newblock
\href{https://doi.org/10.1145/3636501.3636959}{doi:\nolinkurl{10.1145/3636501.3636959}}


\end{thebibliography}
